\documentclass[a4paper,11pt]{article} 
\pdfoutput=1 
\usepackage{jheppub} 

\usepackage{amsmath,graphicx,hyperref}
\usepackage{xcolor}

\newcommand{\fms}[1]{{#1}\!\!\!/}

\newcommand{\mc}{\mathcal}
\newcommand{\mr}{\mathrm}
\newcommand{\mP}{\mathcal{P}}
\newcommand{\mO}{\mathcal{O}}
\newcommand{\mQ}{\mathcal{Q}}

\newcommand{\mB}{\mathcal{B}}
\newcommand{\mM}{\mathcal{M}}
\newcommand{\mR}{\mathcal{R}}

\newcommand{\bmQ}{\bar{\mathcal{Q}}}

\newcommand{\be}{\begin{equation}} 
\newcommand{\ee}{\end{equation}} 
\newcommand{\bea}{\begin{eqnarray}} 
\newcommand{\eea}{\end{eqnarray}}

\newcommand{\n}{\overline{n}}
\newcommand{\nn}{\frac{\fms{\overline{n}}}{2}} 
 
\newcommand{\Pn}{\frac{\fms{n}\fms{\overline{n}}}{4}}

\newcommand{\bl}[1]{{\bf{#1}}}

\newcommand{\blp}[1]{{\bf{#1}}_{\perp}}
\newcommand{\blpu}[1]{{\bf{#1}}^{\perp}}
\newcommand{\blpa}[1]{|{\bf{#1}}_{\perp}|}

\newcommand{\bsp}[1]{{\boldsymbol{#1}}_{\perp}}

\newcommand{\nnb}{\nonumber} 

\newcommand{\as}{\alpha_s} 

\newcommand{\eps}{\epsilon}

\newcommand{\euv}{\eps_{\mr{UV}}}
\newcommand{\eir}{\eps_{\mr{IR}}}

\newcommand{\lp}{\blp{l}}

\newcommand{\bb}{\bl{b}}

\newcommand{\wdt}{\widetilde}

\begin{document}

\allowdisplaybreaks



\title{The heavy quark energy-energy correlator in the back-to-back region}

\def\Seoultech{Institute of Convergence Fundamental Studies and School of Natural Sciences, Seoul National University of Science and Technology, Seoul 01811, Korea}
\def\Pitt{Pittsburgh Particle Physics Astrophysics and Cosmology Center (PITT PACC) \\ Department of Physics and Astronomy, University of Pittsburgh, Pittsburgh, Pennsylvania 15260, USA}
\def\GuangxiU{School of Physical Science and Technology, Guangxi University, Nanning 530004, P. R. China}
\def\GuangxiUKeyLab{Guangxi Key Laboratory for Relativistic Astrophysics, School of Physical Science and Technology, Guangxi University, Nanning 530004, P. R. China}

\author[a]{Lin Dai}
\emailAdd{dailin@gxu.edu.cn}
\affiliation[a]{\GuangxiUKeyLab}
\author[b]{Chul Kim}
\emailAdd{chul@seoultech.ac.kr}
\affiliation[b]{\Seoultech} 
\author[c]{Adam K. Leibovich}
\emailAdd{akl2@pitt.edu}
\affiliation[c]{\Pitt}

\abstract{ 
We study the energy-energy correlator (EEC) in the back-to-back region of $e^+e^-$ annihilation for events initiated by heavy quark pair production. The heavy quark mass $m$ introduces an additional scale between the center-of-mass energy $Q$ and the small transverse momentum $q_T = Q\sqrt{1-z}$, and we consider the two regions $1-z \sim m^2/Q^2$ and $1-z \ll m^2/Q^2$. In the former, the EEC is factorized in soft-collinear effective theory with heavy quark jet functions that carry the full mass dependence. In the latter, the jet functions are refactorized by matching onto boosted heavy quark effective theory, and we compute the resulting shape function at next-to-leading order, treating the collinear-soft and ultrasoft contributions separately with their own rapidity scales. The rapidity logarithm in this region is $\ln (Q/m)$ rather than a logarithm of the impact parameter, which is the effective theory expression of the dead-cone effect. Resumming the large logarithms through the renormalization group in the renormalization and rapidity scales, we combine the two regions into a single expression valid over the entire back-to-back region at NLL$'$ accuracy. Including a nonperturbative factor near the endpoint, we present numerical results for the $b$ quark EEC at $Q = m_Z$ and $Q = 30$~GeV and compare them with the massless case and with a PYTHIA simulation. The heavy quark EEC is enhanced toward the endpoint relative to the massless one, and we quantify this dead-cone enhancement by a factor in impact-parameter space that is independent of $Q$.
}

\maketitle 


\section{Introduction} 
\label{sec1}

The energy-energy correlator (EEC)~\cite{Basham:1978bw,Basham:1978zq} is one of the earliest infrared-safe observables proposed to test QCD. In $e^+e^-$ annihilation, it measures the energy-weighted distribution of the angle between pairs of final-state particles, and it is sensitive to the dynamics of QCD at all angular scales, from collinear splittings at small angles to large angles, where the two particles are nearly back-to-back and recoil against soft and collinear radiation. Since it is defined as a correlation function of energy flow operators~\cite{Hofman:2008ar}, without reference to a jet algorithm, it has a simple field-theoretic structure: it is known analytically at next-to-leading order (NLO)~\cite{Dixon:2018qgp}, its collinear limit is governed by the light-ray operator product expansion~\cite{Hofman:2008ar,Kologlu:2019mfz,Dixon:2019uzg}, and it is well suited for effective theory analyses. In recent years the EEC and its generalizations have attracted renewed interest, both in theory and in measurements at lepton and hadron colliders; see Ref.~\cite{Moult:2025nhu} for a review and Refs.~\cite{CMS:2024mlf,ALICE:2024dfl,Electron-PositronAlliance:2025wzh,Electron-PositronAlliance:2025fhk} for recent measurements.

The back-to-back region, $z \to 1$ where $z = (1-\cos\theta)/2$, is of particular interest. There the EEC is governed by the small transverse momentum $q_T = Q\sqrt{1-z}$ generated by soft and collinear emissions, and the fixed-order expansion is spoiled by Sudakov double logarithms of $1-z$. Their resummation is one of the classic applications of transverse-momentum-dependent (TMD) factorization~\cite{Collins:1981uk,Collins:1981va,Collins:1984kg,deFlorian:2004mp}. In soft-collinear effective theory (SCET)~\cite{Bauer:2000ew,Bauer:2000yr,Bauer:2001yt,Bauer:2002nz} the EEC in this region is factorized into a hard function, jet functions given by moments of the TMD fragmentation functions (FFs), and a TMD soft function~\cite{Moult:2018jzp}, and the rapidity logarithms are resummed through the rapidity renormalization group~\cite{Chiu:2011qc,Chiu:2012ir}. For massless quarks the resummation is now available at very high logarithmic accuracy~\cite{Tulipant:2017ybb,Luo:2019hmp,Ebert:2020sfi,Duhr:2022yyp,Aglietti:2024xwv,Jaarsma:2025tck}, and the back-to-back EEC has been used to extract the strong coupling and the Collins--Soper kernel, as well as to study nonperturbative effects~\cite{Kardos:2018kqj,Kang:2024dja,Aglietti:2026bhu}.

In this paper we study the EEC in the back-to-back region for the events initiated by heavy quark pair production, which we refer to as the heavy quark (HQ) EEC. The heavy quark mass $m$ introduces an additional perturbative scale between the center-of-mass energy $Q$ and $q_T$, so that the HQ EEC is a genuine multi-scale problem and its scaling behavior differs from the massless case once $q_T$ becomes comparable to or smaller than $m$. The mass effects are also of practical relevance: bottom quarks make up a sizable fraction of the hadronic events at the $Z$ pole, and at lower energies the ratio $m/Q$ is no longer small. Quark mass effects in the EEC at fixed order were considered long ago~\cite{Csikor:1983dt,Ali:1984gzn}. More recently, the back-to-back region has been addressed in Refs.~\cite{vonKuk:2024uxe,Aglietti:2024zhg,Aglietti:2026tdy}; we compare our results with these works in Sec.~\ref{sec7}.

The back-to-back region is complementary to the collinear limit, $\theta \ll 1$, where the EEC with heavy quarks has been studied in the context of jet substructure~\cite{Craft:2022kdo,Dai:2024wff,Barata:2025uxp} and measured in charm-tagged jets~\cite{ALICE:2025igw}. In the collinear limit, the mass appears as a transition of the angular scaling at $\theta \sim m/E$, reflecting the mass dependence of the collinear splitting. In the back-to-back limit, the mass is instead compared with the recoil transverse momentum $q_T$, and the observable probes the transverse-momentum-dependent fragmentation of the heavy quark together with the accompanying soft radiation. The two limits thus give access to different aspects of the heavy quark dynamics.

The appropriate framework for the HQ EEC in the back-to-back region is that of the heavy quark TMD distributions. In Ref.~\cite{Dai:2023rvd}, we computed the HQ TMD FF at NLO for $q_T \sim m$ and showed that for $q_T \ll m$ it is refactorized, by matching onto boosted heavy quark effective theory (bHQET), into a matching coefficient at the scale $m$ and a shape function describing the residual radiation in the boosted heavy quark system; see also Refs.~\cite{vonKuk:2023jfd,vonKuk:2024uxe}. With these ingredients, the description of the HQ EEC is rather straightforward: the factorization has the same form as in the massless case, with the jet functions replaced by the moments of the HQ TMD FFs, and all the mass dependence at leading power resides in these HQ EEC jet functions.

The structure of the large logarithms, however, differs from the massless case in the endpoint region $1-z \ll m^2/Q^2$. For massless quarks the rapidity logarithms arise from the separation between the collinear and soft rapidity scales, $\ln (\nu_j/\nu_s) \sim \ln (Qb)$, where $b$ is the impact parameter conjugate to $q_T$, and they grow as the endpoint is approached. For the heavy quark with $q_T \ll m$, the radiation recoiling against it is described by a collinear-soft (csoft) mode whose characteristic rapidity scale is $\nu_r \sim Q/(mb)$, while the ultrasoft (usoft) mode has $\nu_u \sim 1/b$. The rapidity logarithm is therefore $\ln (\nu_r/\nu_u) \sim \ln (Q/m)$, which no longer depends on $b$. This is the origin of the different logarithmic structure of the HQ EEC, and it is the effective theory expression of the dead-cone effect~\cite{Dokshitzer:1991fd,ALICE:2021aqk}, i.e., collinear radiation from a heavy quark of energy $E$ is suppressed at angles smaller than $m/E$, so that the range of rapidity available to emissions with transverse momentum below $m$ is cut off by the mass. As a result, the Sudakov suppression is weaker than in the massless case, and the HQ EEC is enhanced toward the endpoint.

In this work we formulate the HQ EEC in the back-to-back region in the two regions $1-z \sim m^2/Q^2$ and $1-z \ll m^2/Q^2$, resum the large logarithms in both using the renormalization group in the renormalization and rapidity scales, and combine them into a single expression valid over the entire large $z$ region at NLL$'$ accuracy, i.e., next-to-leading logarithmic resummation supplemented by the NLO fixed-order functions. The paper is organized as follows. In Sec.~\ref{sec2}, we review the factorization of the EEC in the back-to-back region for massless quarks. In Sec.~\ref{sec3}, we consider the effect of a non-zero mass for the heavy quark. We obtain the HQ EEC jet function for $1-z \sim m^2/Q^2$ from the HQ TMD FFs, and for $1-z \ll m^2/Q^2$ we refactorize it and compute the bHQET shape function at NLO, with the csoft and usoft contributions treated separately. In Sec.~\ref{sec4}, we resum the large logarithms in each region. In Sec.~\ref{sec5}, we combine the two regions, include the nonperturbative contribution near the endpoint, and present numerical results for the $b$ quark EEC at $Q = m_Z$ and $Q = 30$~GeV. In Sec.~\ref{sec6}, we discuss the dead-cone effect in the HQ EEC and quantify it in $b$ space. A comparison with previous studies is given in Sec.~\ref{sec7}, and we conclude in Sec.~\ref{sec8}.

\section{Factorization of the energy-energy correlator in large $z$ region}
\label{sec2}

\subsection{Energy-energy correlators in full QCD} 

The two-point EEC in $e^+e^-$ annihilation is defined as
\be
\label{defEEC}
\frac{d\Sigma}{dz} = \sum_{i,j} \frac{d\Sigma_{ij}}{dz}
= \frac{1}{4} \sum_{i,j} \int dx_i\, dx_j\, x_i x_j\,
\frac{d\sigma}{dx_i\, dx_j\, dz}\, .
\ee
Here, $x_i = 2 p_i \cdot q / Q^2$ denotes the fraction of the total energy $Q$ carried by parton $i$ (with $q^2 = Q^2$). The angular separation parameter $z$ between the partons with momenta $p_i$ and $p_j$ is defined by
\be
z = \frac{1}{2} (1 - \cos \theta_{ij})\, .
\ee
In Eq.~\eqref{defEEC}, the indices $i$ and $j$ run over all produced partons, and the $i=j$ term gives
\be
\frac{d\Sigma_{i=j}}{dz}
= \frac{1}{4} \int dx_i\, x_i^2\, \frac{d\sigma}{dx_i}\, \delta(z)\, .
\ee
If we integrate the EEC over the full range $z \in [0,1]$, momentum conservation implies
\be
\int_0^1 dz\, \frac{d\Sigma}{dz} = \sigma\, .
\ee
Hence, the EEC is a manifestly infrared-safe (IR-safe) quantity.

At leading order (LO) in $\as$, the EEC is simply given by
\be
\frac{d\Sigma^{(0)}}{dz}
= \frac{\sigma_0}{2}\, [\, \delta(z) + \delta(1 - z)\, ]\, ,
\ee
where $\sigma_0$ denotes the Born-level cross section.
The leading contribution for $z \neq 0,1$ first appears at next-to-leading order (NLO) in $\as$ and is given by~\cite{Basham:1978bw,Basham:1978zq}
\begin{eqnarray}
\frac{1}{\sigma_0} \frac{d\Sigma^{(1)}}{dz}
= \frac{\as C_F}{2\pi}
\frac{3 - 2z}{2(1 - z) z^5}
\Bigl[\, 3z(2 - 3z) + 2(3 - 6z + 2z^2)\ln(1 - z) \Bigr]\, .
\end{eqnarray}

\subsection{The EEC in the back-to-back region}

If the two produced particles are energetic and move in nearly opposite directions, they contribute to the EEC in the large-$z$ region. This contribution can be characterized by the distribution in the small transverse momentum measured with respect to a reference axis, which is chosen to be nearly aligned with the common axis of the two momenta.

\begin{figure}[h]
\begin{center}
\includegraphics[height=6cm]{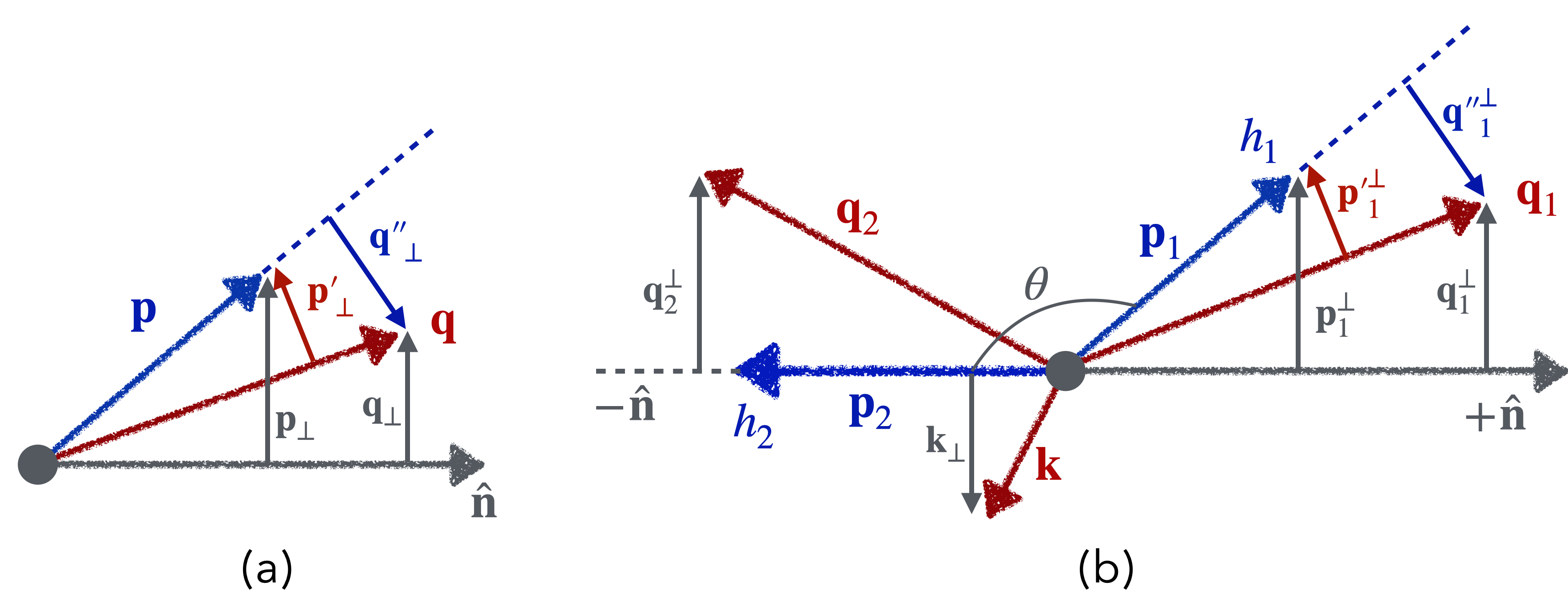}
\end{center}
\vspace{-0.8cm}
\caption{\label{tvmr}
(a) Various transverse momenta: $\blp{v}$ with respect to the reference axis $\hat{\bl{n}}$, $\blp{v'}$ with respect to the total collinear momentum $\bl{q}$, that is, the momentum of the parent collinear parton, and $\blp{v''}$ with respect to the hadron momentum $\bl{p}$.
(b) The frame for the EEC in the back-to-back limit, where the negative reference axis $(-\hat{\bl{n}})$ is chosen to be parallel to the momentum of the hadron $h_2$.
}
\end{figure}

For instance, when we consider the production of two hadrons $h_1$ and $h_2$, we may choose the reference axis such that its negative direction is aligned with the momentum of $h_2$, as illustrated in Fig.~\ref{tvmr}(b).

In the large-$z$ region of the EEC for $e^+e^-$ annihilation, the produced particles are described by $n$-collinear, $\n$-collinear, and soft fields, where $n^{\mu}=(1,\hat{\bl{n}})$ and $\n^{\mu}=(1,-\hat{\bl{n}})$. In Fig.~\ref{tvmr}(b), we denote the total $n$-collinear, $\n$-collinear, and soft momenta by $q_1$, $q_2$, and $k$, respectively.
In $e^+e^-$ annihilation, the total spatial momentum of the produced particles vanishes, and hence we have
\be
\label{ptcons}
\blpu{q}_1+\blpu{q}_2+\blp{k} = 0\ .
\ee

The two observed hadrons $h_1$ and $h_2$ are described by $n$-collinear and $\n$-collinear particles, whose energy fractions are given by
\be 
x_1 = \frac{\n\cdot p_1}{\n\cdot q_1}  \equiv \frac{p_1^+}{q_1^+},~~
x_2 = \frac{n\cdot p_2}{n\cdot q_2}  \equiv \frac{p_2^-}{q_2^-} \ . 
\ee 
Since the energy fractions do not depend on the choice of the reference axis, we can introduce various transverse momenta according to the axis with respect to which they are measured, and relate them to one another. For example, as illustrated in Fig.~\ref{tvmr}(b), the transverse momenta of $h_1$ with respect to $\hat{\bl{n}}$ and to $\bl{q}_1$ are denoted by $\blpu{p}_1$ and $\blpu{p'}_1$, respectively, and they are related by
\be
\blpu{p'}_1 = \blpu{p}_1 - x_1 \blpu{q}_1 = - x_1 \blpu{q''}_1\ ,
\ee
where $\blpu{q''}_1$ is the transverse momentum of $\bl{q}_1$ with respect to the momentum $\bl{p}_1$ of the hadron $h_1$.

We then introduce the transverse momentum $\bl{q}_T$ as
\begin{align}
    \bl{q}_T &= \blpu{q}_2 + \blp{k} + \blpu{q''}_1 \nnb \\
    &= \blpu{q}_2 + \blp{k} +\blpu{q}_1 - \frac{\blpu{p}_1}{x_1} =  - \frac{\blpu{p}_1}{x_1} \ ,
\end{align}
where Eq.~\eqref{ptcons} has been used in the last step. Using $\bl{q}_T$, we express the angular separation $z$ between $h_1$ and $h_2$ as
\begin{align}
    z = \frac{1-\cos\theta}{2} &\simeq \frac{1}{2} \Bigl(1+1-\frac{2(\blpu{p}_1)^2}{p_1^{+2}}\Bigr)  \nnb \\
    &=1-\frac{(\blpu{p}_1)^2}{x_1^2 Q^2} = 1 -\frac{\bl{q}_T^2}{Q^2}\ ,
\end{align}
where $Q$ is the center-of-mass (CM) energy of $e^+e^-$ annihilation and $\n\cdot q_1$ is approximately given by $Q$. Therefore, we can express the EEC in the large-$z$ region in terms of the distribution in the small transverse momentum squared, $\bl{q}_T^2 = Q^2(1-z)$, as follows: 
\begin{align}
    \frac{d\Sigma(z\to1)}{dz} &= \frac{1}{2} \sum_{h_1,h_2}\int dx_1 dx_2 x_1 x_2 \frac{d\sigma}{dx_1 dx_2 dz} \nnb \\
    \label{eecpre}
    &= \frac{1}{2} \int d\bl{q}_T^2 \delta (\bl{q}_T^2 - Q^2(1-z))\sum_{h_1,h_2}\int dx_1 dx_2 x_1 x_2 \frac{Q^2 d\sigma}{dx_1 dx_2 d\bl{q}_T^2} \ .  
\end{align}

Here, in momentum space, the transverse-momentum-dependent (TMD) cross section is factorized as 
\begin{align}
  \frac{d\sigma}{dx_1 dx_2 d\bl{q}_T^2} &=
 \pi \sigma_0 H(Q,\mu) \int d^2\blpu{l}_1 d^2\blpu{l}_2  d^2\blpu{l}_s \, \delta^{(2)} (\bl{q}_T - \blpu{l}_1 -\blpu{l}_2 -\blpu{l}_s ) \nnb \\
 \label{TMDxmom}
 & \times D_{h_1/q} (x_1,\blpu{l}_1, \mu,\nu_+) D_{h_2/\bar{q}} (x_2,\blpu{l}_2, \mu,\nu_-) S(\blpu{l}_s, \mu, \nu_+, \nu_-)\ ,
\end{align}
where $\sigma_0$ is the Born cross section for $e^+e^- \to q\bar{q}$, and $H(Q,\mu)$ is the hard function obtained by integrating out the hard virtual corrections to the electromagnetic current. Here $\nu_+$ ($\nu_-$) is the rapidity renormalization scale associated with the $n$-collinear ($\n$-collinear) sector.
$S(\blpu{l}_s)$ is the TMD soft function, defined as
\be
\label{defSoft}
  S (\blp{l},\mu,\nu_+,\nu_-) = \sum_{X_s} \frac{1}{N_c} \mr{Tr} \bigl\langle 0 \bigl| \tilde{Y}_{\n}^{\dagger} \tilde{Y}_n \bigr| X_s \bigr \rangle 
  \bigl \langle X_s \bigl| \delta^{(2)} (\blp{l} + \bsp{\mP}) \tilde{Y}_{n}^{\dagger} \tilde{Y}_{\n} \bigr| 0 \bigr\rangle , 
\ee
where $N_c$ is the number of colors and $\bsp{\mP}$ is the derivative operator that extracts the transverse momentum from the soft fields.   
The soft Wilson lines with tildes, $\tilde{Y}_{n}$ and $\tilde{Y}_{\n}$, are defined along the paths given in Ref.~\cite{Chay:2004zn}; for example,
\be 
\tilde{Y}_{n}^{\dagger} (x) = \mr{P} \exp \Bigl[ig \int^{\infty}_x ds ~n\cdot A_{s} (n s)\Bigr],  
\ee
where $\mr{P}$ denotes path ordering.

In Eq.~\eqref{TMDxmom}, $D_{h_1/q} (x_1,\blpu{l}_1)$ is the TMD fragmentation function (FF) in the `hadron frame', in which the parent parton $q$ carries the transverse momentum $\blpu{l}_1$ with respect to the momentum of the hadron $h_1$. In terms of $n$-collinear fields in SCET, it is expressed as  
\be 
\label{defTMDFF} 
D_{h/q} (x,\blp{l},\mu,\nu) = \sum_{X_n} \frac{x}{2N_c} \mr{Tr} \langle 0 | \delta \left(\frac{p_+}{x} - \mc{P}_+ \right) \delta^{(2)} (\blp{l} -\bsp{\mP}) \nn \Psi_n^{q} | h(p) X_n \rangle  \langle h(p) X_n | \bar{\Psi}_n^{q} | 0 \rangle , 
\ee
where $\Psi_n^{q} = W_n^{\dagger} \xi_n^q$ is the gauge-invariant $n$-collinear quark field, and the transverse momentum of the hadron $h$ has been set to $\blp{p} = 0$. The TMDFF for the antiquark $\bar{q}$ moving in the $\n$-direction, $D_{h_2/\bar{q}} (x_2,\blpu{l}_2)$,
is defined analogously in terms of $\n$-collinear fields.

In impact-parameter space, introducing the Fourier transforms of the factorized functions,
\be
\label{Fut}
\tilde{f} (\bl{b}) = \int d^2 \blp{l} e^{i\blp{l}\cdot \bl{b}} f(\blp{l}), 
\ee
we express the factorized TMD cross section as 
\begin{align}
 \label{TMDxb}
  \frac{d\sigma}{dx_1 dx_2 d\bl{q}_T^2} &=
 \pi \sigma_0 H(Q,\mu) \int \frac{db}{2\pi} b J_0 (b q_T)   \\ 
 &~~~~~~ \times \tilde{D}_{h_1/q} (x_1,\bl{b}, \mu, \nu_+) \tilde{D}_{h_2/\bar{q}} (x_2,\bl{b}, \mu,\nu_-) \tilde{S}(\bl{b}, \mu, \nu_+, \nu_-),  \nnb
\end{align}
where $q_T \equiv |\bl{q}_T|$, $b\equiv|\bl{b}|$, and $J_0$ is the Bessel function of the first kind of order zero.
Finally, inserting Eq.~\eqref{TMDxb} into Eq.~\eqref{eecpre}, we obtain the factorization theorem for the EEC in the large-$z$ region as follows:
\begin{align}
\label{factEECq}
   \frac{d\Sigma_q(z\to 1)}{dz} &=  \pi Q^2 \sigma_0 H(Q,\mu) \int \frac{db}{4\pi} b J_0 (b Q\sqrt{1-z})   \\
   &~~~~~~ \times J_{q}^+ (\bl{b}, \mu, \nu_+;q_1^+) J_{\bar{q}}^- (\bl{b}, \mu,\nu_-;q_2^-) \tilde{S}(\bl{b}, \mu, \nu_+, \nu_-),  \nnb
\end{align}
where $Q^2 \sim q_1^+ q_2^-$~($Q\sim q_1^+ \sim q_2^-$ in the CM frame) and the quark EEC jet function is given by
\be
  J_{q}^+ (\bl{b},\mu,\nu;q_1^+) = \sum_{h}\int^1_0 dx\, x\, \tilde{D}_{h/q} (x,\bl{b},\mu,\nu;q_1^+).
\ee
If we sum over all possible hadrons and $b$ is much smaller than $1/\Lambda_{\rm QCD}$, the jet function can be obtained perturbatively as
\be
J_{q}^+ (\bl{b},\mu,\nu;q_1^+)  =  \sum_{i=q,g} \int^1_0 dx\, x\, \tilde{D}_{i/q} (x,\bl{b},\mu,\nu;q_1^+).
\ee

At NLO in $\as$, the factorized functions in Eq.~\eqref{factEECq} are given by
\begin{align}
\label{Hnlo}
H(Q,\mu) &= 1+ \frac{\as(\mu) C_F}{2\pi} \Bigl( -3 \ln\frac{\mu^2}{Q^2} -  \ln^2 \frac{\mu^2}{Q^2} - 8 + \frac{7\pi^2}{6} \Bigr)\ , \\
\label{Jqnlo}
J_{q}^+ (\bl{b},\mu,\nu_+;q_1^+) &= 1+ \frac{\as(\mu) C_F}{2\pi} \Bigl[\bigl(2\ln\frac{\nu_+}{q_1^+} + \frac{3}{2} \bigr) \ln\bar{b}^2\mu^2
+2-\frac{2\pi^2}{3} \Bigr]\ , \\ 
\label{Snlo}
\tilde{S} (\bl{b}, \mu, \nu_+, \nu_-) &=1+\frac{\as(\mu) C_F}{2\pi} \Bigl[\bigl(\ln \bar{b}^2\mu^2 - 2\ln\bar{b}^2 \nu_+ \nu_- \bigr) \ln \bar{b}^2 \mu^2 - \frac{\pi^2}{6} \Bigr] \ , 
\end{align}
where $\bar{b} \equiv b e^{\gamma_E}/2$ and $\gamma_E$ is the Euler--Mascheroni constant. The jet function $J_{\bar{q}}^- (\bl{b},\mu,\nu_-;q_2^-)$, which results from the $\n$-collinear interactions, is given by the same expression as $J_{q}$ with the replacement $(\nu_+,q_1^+) \to (\nu_-,q_2^-)$.\footnote{In many situations, the two rapidity scales $\nu_+$ and $\nu_-$, associated with the $n$- and $\n$-collinear sectors respectively, can be identified with a single rapidity scale. For generality, however, we keep the two scales independent throughout this work. Note in particular that $\nu_+ \neq \n\!\cdot\!\nu$ and $\nu_- \neq n\!\cdot\!\nu$.}
The result for $J_q$ in Eq.~\eqref{Jqnlo} has been obtained in the massless quark limit and agrees with that of Ref.~\cite{Moult:2018jzp}. The NNLO and $\mr{N^3LO}$ results have been obtained in Refs.~\cite{Luo:2019hmp} and \cite{Ebert:2020sfi}, respectively.

\section{The heavy quark EEC in the back-to-back region}
\label{sec3}

\subsection{The heavy quark EEC jet function for the region $1-z \sim m^2/Q^2 \ll 1$}
\label{sec31}

When we consider the EEC for heavy quark pair production in $e^+e^-$ annihilation, we can apply essentially the same factorization theorem as in Eq.~\eqref{factEECq}. Here we consider the case in which the heavy quark mass is sizable but still much smaller than the CM energy $Q$. In this case we introduce the heavy quark (HQ) EEC jet function, which is initiated by an energetic heavy quark,
\be
\label{JQdef}
J_{\mQ}^+ (\bl{b},m,\mu,\nu_+;q_1^+) = \sum_h \int^1_0 dx\, x\, \tilde{D}_{h/\mQ} (x,\bl{b},m,\mu,\nu_+;q_1^+)\ .
\ee
Since we consider the region $q_T = Q\sqrt{1-z} \sim m$, the heavy quark and its ($n$-)collinear interactions scale as
\be
\label{pscale}
p^{\mu} = (\n\cdot p, n\cdot p, \blp{p}) = (p_+,p_-,\blp{p}) \sim  Q(1,\lambda^2,\lambda),~~\lambda \sim m/Q,
\ee
with $p^2 \sim m^2$. These interactions are systematically described by $\rm SCET_M$~\cite{Leibovich:2003jd,Rothstein:2003wh,Chay:2005ck}, which admits a systematic power counting in $\lambda$.
Therefore, the factorization theorem for the HQ EEC in the region $1-z \sim m^2/Q^2$ reads
\begin{align}
\label{factHQEECmid}
   \frac{d\Sigma_{\mQ}(1-z \sim m^2/Q^2)}{dz} &=  \pi Q^2 \sigma_0 H(Q,\mu) \int \frac{db}{4\pi} b J_0 (b Q\sqrt{1-z})   \\
   &~~~~~~ \times J_{\mQ}^+ (\bl{b},m, \mu, \nu_+;q_1^+) J_{\bar{\mQ}}^- (\bl{b},m, \mu,\nu_-;q_2^-) \tilde{S}(\bl{b}, \mu, \nu_+, \nu_-).  \nnb
\end{align}
Here the HQ EEC describes whole process initiated by heavy quark pair production, i.e., $e^+e^- \to \mQ \bar{\mQ}$. 
The soft mode contributing to the soft function $\tilde{S}$ scales as $k_s^{\mu} \sim q_T (1,1,1)$. Since the soft function is defined entirely in terms of light-like Wilson lines, it carries no dependence on the heavy quark mass at leading power, and hence it is the same as in the massless case, Eq.~\eqref{Snlo}.

To evaluate the HQ jet function summed over all hadrons, we use the NLO results for the HQ TMDFFs, $\tilde{D}_{\mQ/\mQ}(x,\bb,m)$ and $\tilde{D}_{g/\mQ}(x,\bb,m)$. Here $\tilde{D}_{\mQ/\mQ}$ is given by~\cite{Dai:2023rvd}
\begin{align}
\tilde{D}_{\mQ/\mQ} (x,\bb,m,\mu,\nu_+;q_1^+) &= 1+ \frac{\as C_F}{2\pi}  \Biggl\{ \delta(1-x) \Bigl[\Bigl(2\ln\frac{\nu_+}{q_1^+}+\frac{3}{2} \Bigr) \ln \bar{b}^2 \mu^2 + \frac{1}{2} \ln  m^2 \bar{b}^2\Bigr] \nnb \\
\label{DQQb}
&+\Bigl(\frac{2x}{1-x}\Bigr)_+ \Bigl[2K_0 \Bigl(\frac{1-x}{x}mb\Bigr) +2\ln(1-x) -1\Bigr] \\
&+2(1-x)K_0 \Bigl(\frac{1-x}{x}mb\Bigr)-\Bigl(\frac{4x}{1-x} \ln(1-x)\Bigr)_+  \nnb \\
&-2(1-x) \Bigl[\frac{mb}{1-x} K_1 \Bigl(\frac{1-x}{x}mb\Bigr)-\frac{x}{(1-x)^2} \Bigr] \Biggr\}\ ,  \nnb
\end{align}
where $K_{0,1}$ are the modified Bessel functions of the second kind. The gluon TMDFF is computed as
\be
\label{DgQb}
\tilde{D}_{g/\mQ} (x, \bb,m) =  \frac{\as C_F}{\pi} \Bigl[\frac{1+(1-x)^2}{x} K_0 (mb)-\frac{1-x}{x} mb K_1(mb)\Bigr]\ . 
\ee
Taking the $x$-weighted moment of Eq.~\eqref{JQdef} and summing over the partonic channels $i=\mQ,g$, we obtain the NLO result for the HQ EEC jet function,
\begin{align}
    J_{\mQ}^+ (\bb, m,\mu,\nu_+;q_1^+) &= \int^1_0 dx\, x \Bigl[\tilde{D}_{\mQ/\mQ}(x,\bb,m,\mu,\nu_+;q_1^+) + \tilde{D}_{g/\mQ}(x,\bb,m)\Bigr] \nnb \\
    &= 1+ \frac{\as C_F}{2\pi} \Bigl[ \Bigl(2\ln\frac{\nu_+}{q_1^+} +\frac{3}{2}\Bigr) \ln \bar{b}^2\mu^2 + \frac{4}{3}\ln\bar{b}^2m^2 -\frac{31}{18}+f_0 (mb)+\frac{8}{3} K_0 (mb)  \nnb \\ 
    \label{JQnlo}
    &~~~~~~+f_1(mb) - m b K_1(mb)  \Bigr]\ , 
\end{align}
where $f_{0,1}$ are given by the integral forms
\begin{align}
\label{f0}
 f_0 (mb) &= 2\int^1_0 dx \frac{x(1+x^2)}{1-x} \Bigl[K_0 \Bigl(\frac{1-x}{x} mb\Bigr) + \ln\bigl[(1-x) m\bar{b}\bigr] \Bigr]\ , \\
\label{f1}
 f_1 (mb) &= -2\int^1_0 dx\,  x \Bigl[mb K_1 \Bigl(\frac{1-x}{x} mb\Bigr) -\frac{x}{1-x}\Bigr]\ .
\end{align}
When $Q \gg q_T \gg m$, the impact parameter scales as $b \sim 1/q_T$, so that $mb$ goes to zero. In this limit, the functions appearing in Eq.~\eqref{JQnlo} reduce to
\be
\label{mb0}
\begin{aligned}
    K_0 (mb) &\to - \ln m\bar{b},~~~ mb\, K_1(mb) \to 1, \\
    f_0 (mb) &\to \frac{85}{18}-\frac{2\pi^2}{3},~~~f_1(mb) \to 0 .
\end{aligned}
\ee
Inserting these results into Eq.~\eqref{JQnlo}, we recover the massless-quark result for $J_q^+$ given in Eq.~\eqref{Jqnlo}. The jet function $J^-_{\bar{\mQ}} (\bb,m,\mu,\nu_-;q_2^-)$ for the $\n$-collinear heavy antiquark is given by the same expression as $J^+_{\mQ}$ with the replacement $(\nu_+,q_1^+) \to (\nu_-,q_2^-)$.

\subsection{The heavy quark EEC jet function for the region $1-z \ll m^2/Q^2 \ll 1$}

In the endpoint region, $1-z = q_T^2/Q^2 \ll m^2/Q^2$, the transverse momentum of the heavy quark $(\sim q_T)$ is much smaller than its mass $m$. In order to describe the fluctuations at this small transverse momentum, we therefore have to descend to modes of lower virtuality, after integrating out the collinear interactions with virtuality $k_c^2 \sim m^2$.
In the boosted heavy quark system, the remaining residual interactions are collinear-soft~(csoft), and the $n$-csoft mode scales as
\be
\label{rcs}
k_{ncs}^{\mu} = (k_{ncs}^+,k_{ncs}^-,\blpu{k}_{ncs})  \sim \varepsilon Q (1, m^2/Q^2,m/Q) \sim \varepsilon Q(1,\lambda^2,\lambda)\ ,
\ee
where the small parameter $\varepsilon$ is power counted as $\varepsilon \sim q_T/m \ll 1$. These interactions are systematically described by boosted heavy quark effective theory~(bHQET)~\cite{Fleming:2007xt,Kim:2020dgu,Dai:2021mxb,Beneke:2023nmj}. At leading power in the heavy quark limit, the Lagrangian for the residual $n$-csoft interactions reads
\be
\label{bHQETL}
\mathcal{L}^{(0)}_{\rm bHQET} = \bar{h}_n v\cdot i D \nn h_n,
\ee
where the bHQET spinor $h_n$ satisfies the same projection relations as the collinear spinor in $\rm SCET_M$,
\be
\label{hproj}
\fms{n} h_n = 0,~~\Pn h_n = h_n.
\ee
The velocity vector $v$ in Eq.~\eqref{bHQETL} is normalized as $v^2 =1$, and its components scale as $(v_+,v_-,\blp{v}) \sim (Q/m, m/Q,1)$. In the endpoint region of the EEC, where $q_T\ll m$, we choose $\blp{v} = 0$.

Therefore, in the endpoint region, where $\blpa{l} \ll m$, we match onto bHQET and refactorize the HQ TMDFF into
\be
\label{facHQTMDFF}
D_{h/\mQ} (x,\blp{l},m,\mu,\nu_+;q_1^+) = C_{\mQ} (m,\mu)\, B_{h/\mQ} (x,\blp{l},m,\mu,\nu_+;q_1^+),
\ee
where $C_{\mQ}$ is the matching coefficient obtained by integrating out the collinear interactions of virtuality $k_c^2 \sim m^2$. At NLO it is given by~\cite{Fleming:2007xt,Neubert:2007je,Fickinger:2016rfd}
\be
\label{CQnlo}
C_{\mQ} (m,\mu) = 1+\frac{\as C_F}{4\pi} \Bigl(\ln\frac{\mu^2}{m^2} + \ln^2\frac{\mu^2}{m^2} + 4 + \frac{\pi^2}{6} \Bigr)\ .
\ee
In Eq.~\eqref{facHQTMDFF}, $B_{h/\mQ}$ is the TMD shape function, which describes the residual interactions in the boosted heavy quark system. For $n$-csoft residual interactions it is defined as
\begin{align}
B_{h/\mQ} (x,\blp{l},m,\mu,\nu_+;q_1^+) &= \frac{v_+}{2} \sum_{X_r} \frac{1}{2N_c} \mr{Tr} \langle 0 | \delta\Bigl( \frac{p_+}{x} - mv_+ - i\partial_+ \Bigr) \delta^{(2)} (\blp{l} -i\bsp{\partial}) Y_{\n}^{ncs\dagger} h_n | h(p) X_r \rangle  \nnb \\
\label{Shdef}
&~~~\times \langle h(p) X_r | \bar{h}_n Y_{\n}^{ncs} \nn  |0\rangle\ .
\end{align}
Here the final-state hadron $h$ carries the momentum $p^{\mu}=m_h v^{\mu}$, and $X_r$ denotes the remaining csoft final states. The derivative $i\partial^{\mu}$ in the arguments of the delta functions extracts the residual csoft momentum from the effective-theory fields, and $Y_{\n}^{ncs}$ is the Wilson line of the $n$-csoft gluons, which follows directly from $W_n$ upon the replacement $\n\cdot A_n \to \n\cdot A_{ncs}$, where $A_n~(A_{ncs})$ denotes the collinear~(csoft) gluon field in the $n$-direction.

As analyzed in Ref.~\cite{Dai:2023rvd}, the variation of the momentum fraction $x$ in the shape function is relevant only in the region $1-x \sim \mO (\varepsilon)$, since the largest momentum component of the residual interaction is $k_{ncs}^+ \sim \varepsilon Q$. The shape function in Eq.~\eqref{Shdef} therefore provides an accurate distribution in $x$ only near the endpoint $x \to 1$. When the EEC is obtained by taking the $x$-weighted moment, however, the variation of $x$ over the full range $x \in [0,1]$ has to be taken into account. At leading power we may then neglect the variation induced by the residual interactions, so that the argument of the delta function in Eq.~\eqref{Shdef} becomes proportional to $(1-x)$,
\be
\label{Lambdabar}
\frac{p_+}{x} - mv_+ - k_+ = \frac{1-x}{x} mv_+ + \frac{\bar{\Lambda} v_+}{x} - k_+ \approx (1-x) mv_+\ ,
\ee
where $\bar{\Lambda}= m_h - m$ is the mass gap between the heavy hadron and the heavy quark. The Jacobian $1/(mv_+)$ arising from this delta function combines with the prefactor $v_+/2$ in Eq.~\eqref{Shdef} to give the factor $1/(2m)$ in Eq.~\eqref{mShdef} below.

Consequently, at leading power in $q_T/m \sim 1/(mb) \ll 1$, the shape function reduces to $B_{h/\mQ}(x,\blp{l}) \approx \delta(1-x) \mB_{h/\mQ}(\blp{l})$, where
\begin{align}
\label{mShdef}
\mB_{h/\mQ} (\blp{l},m,\mu,\nu_+;q_1^+) = \frac{1}{2m} \sum_{X_r} \frac{1}{2N_c} \mr{Tr} \langle 0 |  \delta^{(2)} (\blp{l} -i\bsp{\partial}) Y_{\n}^{ncs\dagger} h_n | h(p) X_r \rangle
\langle h(p) X_r | \bar{h}_n Y_{\n}^{ncs} \nn  |0\rangle\ .
\end{align}
At the parton level, i.e.~for $h = \mQ$, the shape function $\mB_{\mQ/\mQ}$ is normalized at LO in $\as$,
\be
\label{BLO}
\mB_{\mQ/\mQ}^{(0)} (\blp{l}) = \sum_{s}\frac{\delta^{(2)} (\blp{l})}{4N_c m} \mr{Tr} \langle 0 | h_n | \mQ_s \rangle
\langle \mQ_s | \bar{h}_n \nn  |0\rangle = \delta^{(2)}(\blp{l}),
\ee
where we have used the spin sum rule for the bHQET spinor~\cite{Dai:2021mxb},
\be
\label{spinsum}
\sum_s h_n^{\alpha} | \mQ_s \rangle
\langle \mQ_s | \bar{h}_n^{\beta} = m\fms{n} \delta^{\alpha\beta}.
\ee

Accordingly, the HQ EEC jet function is refactorized at leading power in $1/(mb)$,
\be
\label{refacJ}
J_{\mQ}^+ (\bl{b},m,\mu,\nu_+;q_1^+) = C_{\mQ} (m,\mu) \sum_h  \tilde{\mB}_{h/\mQ} (\bl{b},m,\mu,\nu_+;q_1^+)
\approx C_{\mQ} (m,\mu)  \mB_{\mQ}^+ (\bl{b},m,\mu,\nu_+;q_1^+)\ ,
\ee
where $\tilde{\mB}_{h/\mQ} (\bl{b})$ is the Fourier transform of $\mB_{h/\mQ} (\blp{l})$, as defined in Eq.~\eqref{Fut}. In the last, approximate step of Eq.~\eqref{refacJ} for the parton level function $\mB_{\mQ}^+$ we have neglected the $\mQ \to g$ process, since it is suppressed in the limit $mb \to \infty$.
Finally, the factorized result for the HQ EEC in the region $1-z = q_T^2/Q^2\ll m^2/Q^2$ reads
\begin{align}
\label{factHQEECend}
   \frac{d\Sigma_{\mQ} (1-z \ll m^2/Q^2)}{dz} &=  \pi Q^2 \sigma_0 H(Q,\mu) M(m,\mu) \int \frac{db}{4\pi} b J_0 (b Q\sqrt{1-z})   \\
   &~~~~~~ \times \mB_{\mQ}^+ (\bl{b},m, \mu, \nu_+;q_1^+) \mB_{\bar{\mQ}}^- (\bl{b},m, \mu,\nu_-;q_2^-) \tilde{U}(\bl{b}, \mu, \nu_+, \nu_-),  \nnb
\end{align}
where $M(m,\mu) = |C_{\mQ}(m,\mu)|^2$. The ultrasoft~(usoft) function $\tilde{U}$, which describes the usoft interactions scaling as $k_{us}^{\mu}\sim q_T(1,1,1)$ with $q_T \ll m$, has the same operator structure as the soft function $\tilde{S}$ in Eq.~\eqref{factHQEECmid}, and hence at NLO in $\as$ it is given by the same result as Eq.~\eqref{Snlo}.\footnote{
Beyond NLO the two functions differ. At NNLO, for instance, the usoft function, which is defined at the scale $\mu \sim q_T \ll m$, cannot describe the process $g \to \mQ \bar{\mQ}$, whereas the soft function can.
}

Let us now turn to the one-loop calculation of the shape function $\mB_{\mQ/\mQ}(\blp{l})$ in bHQET.
It is convenient to work with the distribution in $\blp{l}^2$, defined as $\bar{\mB}_{\mQ}(\blp{l}^2) = \pi \mB_{\mQ/\mQ} (\blp{l})$, which satisfies
\be
\label{lrel}
\int d^2 \lp\, \mB_{\mQ/\mQ} (\lp) = \pi \int d\lp^2\, \mB_{\mQ/\mQ} (\lp) = \int d\lp^2\, \bar{\mB}_{\mQ} (\lp^2)\ .
\ee

\begin{figure}[t]
\begin{center}
\includegraphics[height=3cm]{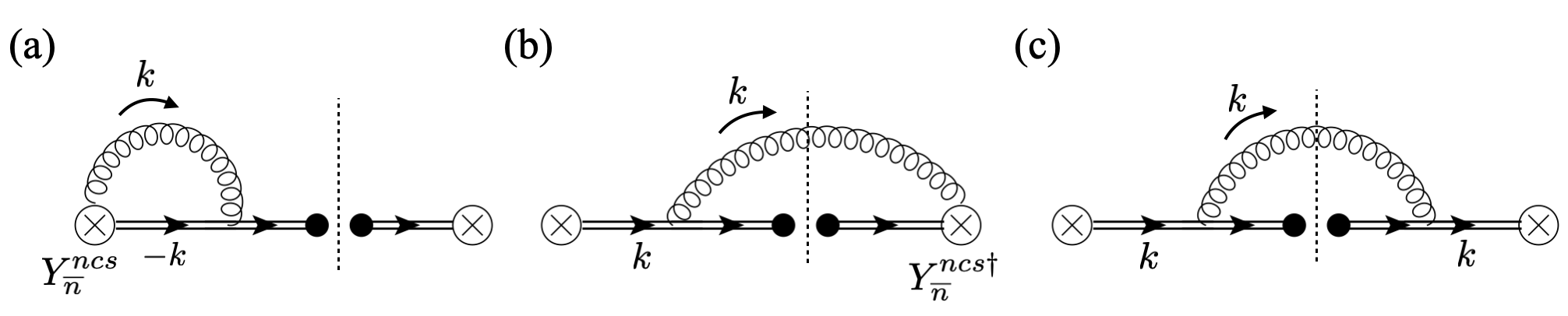}
\end{center}
\vspace{-0.8cm}
\caption{\label{fig2}
One-loop diagrams for the $\mQ \to \mQ$ process contributing to the HQ TMD shape function in bHQET. The self-energy diagrams, as well as the mirror diagrams of (a) and (b), are not shown.
The final-state momentum of the heavy quark is $p^{\mu} = mv^{\mu}$ with $\blp{v} = 0$, while in the real emission diagrams (b) and (c) the total outgoing momentum is $q_1^{\mu} = mv^{\mu} + k^{\mu}$, with $\blp{l} = \blp{k}$.  }
\end{figure}

The Feynman diagrams contributing to $\bar{\mB}_{\mQ}$ at one loop are shown in Fig.~\ref{fig2}, where the gluons mediate the residual csoft interactions scaling as in Eq.~\eqref{rcs}. For a TMD distribution built out of csoft interactions, the overlap with the ultrasoft~(usoft) mode~\cite{Manohar:2006nz}, whose momentum scales as $k_{us}^{\mu} \sim  \varepsilon Q(\lambda, \lambda, \lambda)$ with $\varepsilon Q \lambda \sim q_T \ll m$, has to be subtracted.
As explained in Refs.~\cite{Dai:2023rvd,Chay:2020jzn}, the subtracted usoft contributions give rise to rapidity divergences, since the usoft mode cannot resolve the large rapidity scale of the csoft mode, $k_{ncs}^+ \sim \varepsilon Q \sim (q_T/m)Q$.

The virtual contribution from the diagram in Fig.~\ref{fig2}(a), including the usoft subtraction, has been computed in Ref.~\cite{Chay:2020jzn},
\be
\label{Ma}
    \bar{M}_a (\blp{k}^2) = \frac{\as C_F}{2\pi} \Bigl[-\frac{1}{2}\Bigl(\frac{1}{\euv^2}-\frac{1}{\eir^2}\Bigr)-\frac{1}{2} \ln \frac{\mu^2}{m^2}\Bigl(\frac{1}{\euv}-\frac{1}{\eir}\Bigr)+\Bigl(\frac{1}{\eta}+\ln\frac{\nu_+}{q_1^+}\Bigr)\Bigl(\frac{1}{\euv}-\frac{1}{\eir}\Bigr)\Bigr] \delta(\blp{k}^2)\ .
\ee
Throughout this paper we use dimensional regularization ($D=4-2\eps$) for both the ultraviolet~(UV) and the infrared~(IR) divergences, and we work in the $\overline{\rm MS}$ scheme with $4\pi \mu^2_{\rm \overline{MS}} = \mu^2 e^{\gamma_E}$.
In order to regulate the rapidity divergence, denoted by $1/\eta$, we modify the csoft Wilson line to be~\cite{Chiu:2012ir}
\be
\label{Yncs}
Y_{\n}^{ncs} = \sum_{\rm perm} \exp \Biggl[-\frac{g}{i\partial_+}\Bigl(\frac{\nu_+}{|i\partial_+|}\Bigr)^{\eta} \n \cdot A_{ncs}
\Biggr]\ .
\ee

The naive real contribution from the diagram in Fig.~\ref{fig2}(b) is given by
\begin{align}
 \wdt{M}_b (\blp{k}^2) &= \frac{\as C_F}{4\pi} \frac{(\mu^2 e^{\gamma_E})^{\eps}}{\Gamma(1-\eps)} \int_0^{\infty} \frac{dk_+}{k_+^2} \frac{v_+}{v\cdot k} (\blp{k}^2)^{-\eps} \nnb \\
 \label{tMb}
 &=  \frac{\as C_F}{2\pi} \frac{(\mu^2 e^{\gamma_E})^{\eps}}{\Gamma(1-\eps)} (\blp{k}^2)^{-\eps} \int^{\infty}_0 \frac{dy}{y} \frac{1}{\blp{k}^2 + y^2 m^2}\ ,
\end{align}
where $y \equiv k_+/q_1^+ \approx k_+/(mv_+)$.
Note that in the bHQET calculation the residual csoft momentum of the gluon, $k_+$, is integrated up to infinity, even though it is power counted to be much smaller than $mv_+$. In deriving the second line we have set the heavy quark velocity to $v^{\mu} = v_+ n^{\mu}/2+ \n^{\mu} /(2v_+)$ and written the denominator of the heavy quark propagator as
\be
\label{vdotk}
v\cdot k = \frac{v_+}{2} k_- + \frac{1}{2v_+} k_+ = \frac{v_+}{2k_+} \Bigl(\blp{k}^2 + \frac{k_+^2}{v_+^2} \Bigr)
= \frac{v_+}{2k_+} \Bigl(\blp{k}^2 + y^2 m^2 \Bigr)\ ,
\ee
where $k_- = \blp{k}^2/k_+$ follows from the on-shell condition $k^2=0$ for the emitted csoft gluon.

When the emitted gluon becomes usoft, the naive csoft contribution of Eq.~\eqref{tMb} overlaps with the usoft function $\tilde{U}$, and this overlap has to be subtracted. Taking the usoft limit of the gluon momentum $k$, the zero-bin contribution to be subtracted is given by
\be
\label{Mbzb}
M_b^{\varnothing} (\blp{k}^2) = \frac{\as C_F}{2\pi} \frac{(\mu^2 e^{\gamma_E})^{\eps}}{\Gamma(1-\eps)} \Bigl(\frac{\nu_+}{q_1^+}\Bigr)^{\eta}
\int^{\infty}_0 dy\, y^{-1-\eta} \frac{1}{(\blp{k}^2)^{1+\eps}}\ .
\ee
Here we have inserted the rapidity regulator of Eq.~\eqref{Yncs}, which regulates the rapidity divergence arising when the zero-bin gluon momentum $k_+$ goes to infinity $(y\to \infty)$.\footnote{
With the rapidity regularization parameter taken to be positive ($\eta = 0+$), the rapidity divergence as $k_+ \to \infty$ is consistently regulated.
}
The properly subtracted one-loop contribution is therefore given by
\begin{align}
\bar{M}_b (\blp{k}^2) &= \wdt{M}_b (\blp{k}^2) - M_b^{\varnothing} (\blp{k}^2) \nnb \\
\label{barMb}
&= \frac{\as C_F}{2\pi} \frac{(\mu^2 e^{\gamma_E})^{\eps}}{\Gamma(1-\eps)} \Biggl\{ \Biggl[\int^{\infty}_1  \frac{dy}{y} \frac{(\blp{k}^2)^{-\eps}}{\blp{k}^2 + y^2 m^2} - \Bigl(\frac{\nu_+}{q_1^+}\Bigr)^{\eta}
\int^{\infty}_1 dy\, y^{-1-\eta} \frac{1}{(\blp{k}^2)^{1+\eps}}\Biggr] \\
&~~~~~~+\int^1_0 \frac{dy}{y} \Biggl[\frac{(\blp{k}^2)^{-\eps}}{\blp{k}^2 + y^2 m^2} -  \frac{1}{(\blp{k}^2)^{1+\eps}}\Biggr]\Biggr\}\ . \nnb
\end{align}
Note that we have not applied the rapidity regulator in the range $y\in [0,1]$, since a rapidity divergence can only arise as $k_+ \to \infty$. The divergence as $y\to 0$ is an ordinary soft divergence which, after the zero-bin subtraction, is regulated by dimensional regularization, as we shall see below.

The first term in the first square bracket of Eq.~\eqref{barMb} is finite as $y\to \infty$, and, since it is also finite as $\eps \to 0$, it is evaluated at $\eps = 0$ to give
\begin{align}
\label{barMb1}
\bar{M}_{b1} &= \frac{\as C_F}{2\pi} \frac{(\mu^2 e^{\gamma_E})^{\eps}}{\Gamma(1-\eps)} \int^{\infty}_1  \frac{dy}{y} \frac{(\blp{k}^2)^{-\eps}}{\blp{k}^2 + y^2 m^2} = \frac{\as C_F}{2\pi} \frac{\ln (1+\blp{k}^2/m^2)}{2\blp{k}^2} \nnb \\
&= \frac{\as C_F}{2\pi} \Bigl[\frac{1}{2m^2} - \frac{1}{4m^2} \Bigl(\frac{\blp{k}^2}{m^2}\Bigr) + \mO\Bigl(\frac{\blp{k}^4}{m^6}\Bigr) \Bigr]\ .
\end{align}
Since we work in the region $q_T^2 \ll m^2$, this contribution can safely be neglected.
The second term in the first square bracket of Eq.~\eqref{barMb} contains the rapidity divergence, 
\begin{align}
\bar{M}_{b2} &= -\frac{\as C_F}{2\pi} \frac{(\mu^2 e^{\gamma_E})^{\eps}}{\Gamma(1-\eps)} \Bigl(\frac{\nu_+}{q_1^+}\Bigr)^{\eta}
\int^{\infty}_1 dy\, y^{-1-\eta} \frac{1}{(\blp{k}^2)^{1+\eps}} \nnb \\
\label{barMb2}
&=\frac{\as C_F}{2\pi} \Bigl(\frac{1}{\eta} + \ln\frac{\nu_+}{q_1^+} \Bigr) \Biggl[\delta (\blp{k}^2) \Bigl(\frac{1}{\eir} + \ln \frac{\mu^2}{\Lambda^2} \Bigr) -\Bigl(\frac{1}{\blp{k}^2}\Bigr)_{\Lambda^2} \Biggr]\ .
\end{align}
Here, in order to isolate the IR divergence as $\blp{k}^2 \to 0$, we have employed the so-called $\Lambda^2$-distribution, a dimensionful plus distribution defined as
\be
\label{Lamdist}
[f(\blp{k}^2)]_{\Lambda^2} = f (\blp{k}^2) - \delta(\blp{k}^2) \int^{\Lambda^2}_0 d\blp{l}^2\, f(\blp{l}^2)\ .
\ee

The remaining term, given in the second line of Eq.~\eqref{barMb}, is genuinely IR divergent. Denoting its integrand by
\be
\label{gdef}
g(y,\blp{k}^2) \equiv \frac{(\blp{k}^2)^{-\eps}}{\blp{k}^2 + y^2 m^2} -  \frac{1}{(\blp{k}^2)^{1+\eps}}\ ,
\ee
and applying the $\Lambda^2$-distribution, this contribution reads
\begin{align}
\label{barMb3}
\bar{M}_{b3} &= \frac{\as C_F}{2\pi} \frac{(\mu^2 e^{\gamma_E})^{\eps}}{\Gamma(1-\eps)} \int^1_0 \frac{dy}{y}
\Biggl\{\delta(\blp{k}^2) \int^{\Lambda^2}_0 d\blp{q}^{2}\, g(y,\blp{q}^{2}) + [g(y,\blp{k}^2)]_{\Lambda^2}\Biggr\}  \\
&= \frac{\as C_F}{2\pi} \frac{(\mu^2 e^{\gamma_E})^{\eps}}{\Gamma(1-\eps)} \int^1_0 \frac{dy}{y}
\Biggl\{\delta(\blp{k}^2) \Bigl[\int^{\infty}_0 d\blp{q}^{2}\, g(y,\blp{q}^{2}) - \int^{\infty}_{\Lambda^2} d\blp{q}^{2}\, g(y,\blp{q}^{2})\Bigr]+ [g(y,\blp{k}^2)]_{\Lambda^2}\Biggr\}\ . \nnb
\end{align}
In the second line, only the first term, which involves the integral over $\blp{q}^2 \in [0,\infty]$, is IR divergent; all the remaining terms are IR finite and can safely be evaluated at $\eps =0$.

Combining the results of Eqs.~\eqref{barMb2} and \eqref{barMb3}, we obtain
\begin{align}
\label{Mbr}
\bar{M}_b (\blp{k}^2)  &= \frac{\as C_F}{2\pi} \Biggl\{ \Bigl(\frac{1}{\eta} + \ln\frac{\nu_+}{q_1^+} \Bigr) \Bigl[\delta (\blp{k}^2) \Bigl(\frac{1}{\eir} + \ln \frac{\mu^2}{\Lambda^2} \Bigr) -\Bigl(\frac{1}{\blp{k}^2}\Bigr)_{\Lambda^2} \Bigr]  \\
&\hspace{0.5cm} + \delta (\blp{k}^2) \Bigl(-\frac{1}{2\eir^2} - \frac{1}{2\eir} \ln \frac{\mu^2}{m^2} - \frac{1}{4} \ln^2 \frac{\mu^2}{m^2} + \frac{1}{4} \ln^2 \frac{m^2}{\Lambda^2} + \frac{\pi^2}{24} \Bigr) + \frac{1}{2} \Bigl(\frac{1}{\blp{k}^2}\ln \frac{\blp{k}^2}{m^2} \Bigr)_{\Lambda^2} \Biggr\}\ . \nnb
\end{align}
Note that all the IR divergences appearing here are converted into UV divergences once the virtual contribution $\bar{M}_a$ of Eq.~\eqref{Ma} is added.

The diagram in Fig.~\ref{fig2}(c) has no zero-bin contribution, and is given by
\begin{align}
\bar{M}_c (\blp{k}^2) &= - \frac{\as C_F}{\pi} \frac{(\mu^2 e^{\gamma_E})^{\eps}}{\Gamma(1-\eps)} \int^{\infty}_0 dy \frac{y m^2 (\blp{k}^2)^{-\eps}}{(\blp{k}^2+y^2 m^2)^2} \nnb \\
\label{Mc}
&\approx
 -\frac{\as C_F}{\pi} \frac{(\mu^2 e^{\gamma_E})^{\eps}}{\Gamma(1-\eps)} \int^1_0 dy \frac{y m^2 (\blp{k}^2)^{-\eps}}{(\blp{k}^2+y^2 m^2)^2}\ ,
\end{align}
where we have dropped the contribution from the range $y\in [1,\infty]$: since $\blp{k}^2 \ll y^2 m^2$ there, it is suppressed by $\blp{k}^2/m^2 \sim q_T^2/m^2$.
Equation~\eqref{Mc} contains only an IR divergence as $\blp{k}^2 \to 0$, so that, evaluating it in the same way as Eq.~\eqref{barMb3}, we obtain
\begin{align}
\label{Mcr}
\bar{M}_c (\blp{k}^2) = \frac{\as C_F}{2\pi} \Bigl[\delta (\blp{k}^2) \Bigl(\frac{1}{\eir} + \ln \frac{\mu^2}{\Lambda^2} \Bigr) -\Bigl(\frac{1}{\blp{k}^2}\Bigr)_{\Lambda^2} \Bigr]\ .
\end{align}

Finally, using the results of Eqs.~\eqref{Ma}, \eqref{Mbr} and \eqref{Mcr}, we obtain the bare NLO result for the bHQET shape function $\bar{\mB}_{\mQ}$,
\begin{align}
\bar{\mB}_{\mQ}^{(1)} (\blp{k}^2,m,\mu,\nu_+;q_1^+) &= 2(\bar{M}_a + \bar{M}_b) + \bar{M}_c + Z_h + R_h \nnb \\
\label{Bnlo}
&\hspace{-2cm} = \frac{\as C_F}{2\pi} \Biggl\{ \Bigl(\frac{2}{\eta} +2 \ln\frac{\nu_+}{q_1^+} +1\Bigr) \Bigl[\delta (\blp{k}^2) \Bigl(\frac{1}{\euv} + \ln \frac{\mu^2}{\Lambda^2} \Bigr) -\Bigl(\frac{1}{\blp{k}^2}\Bigr)_{\Lambda^2} \Bigr]  \\
&\hspace{-1.5cm} + \delta (\blp{k}^2) \Bigl(-\frac{1}{\euv^2} - \frac{1}{\euv} \ln \frac{\mu^2}{m^2} - \frac{1}{2} \ln^2 \frac{\mu^2}{m^2} + \frac{1}{2} \ln^2 \frac{m^2}{\Lambda^2} + \frac{\pi^2}{12} \Bigr) +  \Bigl(\frac{1}{\blp{k}^2}\ln \frac{\blp{k}^2}{m^2} \Bigr)_{\Lambda^2} \Biggr\}\ , \nnb
\end{align}
where the factor of two in front of $(\bar{M}_a + \bar{M}_b)$ accounts for the mirror diagrams, and $Z_h+R_h$ is the self-energy correction to the bHQET field $h_n$, given by
\be
\label{Zh}
Z_h+R_h = \frac{\as C_F}{2\pi} \Bigl(\frac{1}{\euv}-\frac{1}{\eir} \Bigr) \delta(\blp{k}^2).
\ee
The result in Eq.~\eqref{Bnlo} is IR finite and contains only UV and rapidity divergences. The NLO result for the antiquark shape function $\bar{\mB}_{\bar{\mQ}}$ is obtained from Eq.~\eqref{Bnlo} by the replacement $(\nu_+,q_1^+) \to (\nu_-,q_2^-)$.

Renormalizing Eq.~\eqref{Bnlo} in the $\overline{\rm MS}$ scheme, i.e.~subtracting the $1/\euv$ and $1/\eta$ poles, and Fourier transforming to $b$-space, we obtain
\begin{align}
\mB^{+(1)}_{\mQ} (\bb, m,\mu,\nu_+;q_1^+) &= \int d^2 \blp{k}\, e^{i\blp{k}\cdot \bb}\, \mB^{(1)}_{\mQ/\mQ} (\blp{k})
= \frac{1}{\pi} \int d^2 \blp{k}\, e^{i\blp{k}\cdot \bb}\, \bar{\mB}^{(1)}_{\mQ} (\blp{k}^2) \nnb \\
\label{bBnlo}
&\hspace{-1cm}=  \frac{\as C_F}{2\pi} \Biggl[ \Bigl(2\ln\frac{\nu_+}{q_1^+} +1\Bigr) \ln \bar{b}^2 \mu^2   - \frac{1}{2} \ln^2 \frac{\mu^2}{m^2} + \frac{1}{2} \ln^2 m^2 \bar{b}^2 + \frac{\pi^2}{12} \Biggr]\ .
\end{align}
This shape function contains large single and double logarithms, which have to be resummed for the perturbative result to be reliable. They can be resummed systematically by evolving the ordinary renormalization scale $(\mu)$ and the rapidity scale $(\nu_+)$ to the characteristic scales $(\mu_r,\nu_r^+)$ that minimize the large logarithms in the fixed-order result of Eq.~\eqref{bBnlo}. The characteristic renormalization scale should be chosen to be of order $q_T$, i.e.~$\mu_r \sim q_T \sim 1/b$, and the characteristic rapidity scale $\nu_r^+$ is then fixed by minimizing the remaining logarithms. For example, if we choose the renormalization scale as $\mu_r = a/\bar{b}$, where $a$ is an arbitrary constant of $\mO(1)$, the logarithmic terms in the square bracket of Eq.~\eqref{bBnlo} become
\begin{align}
\label{minlog}
\Bigl(2\ln\frac{\nu_r^+}{q_1^+} +1\Bigr) \ln a^2 - \frac{1}{2} \Bigl(\ln a^2  - \ln m^2 \bar{b}^2 \Bigr)^2  +\frac{1}{2} \ln^2 m^2 \bar{b}^2 = 2 \ln a^2\, \ln \Bigl(\frac{\nu_r^+}{q_1^+} \cdot m\bar{b} \Bigr) + \mO(1)\ .
\end{align}
Therefore the characteristic rapidity scale must be chosen as
\be
\label{nur}
\nu_r^+ \sim \frac{q_1^+}{m\bar{b}} \sim \frac{Q}{m\bar{b}}\ .
\ee
This is consistent with the modification of the csoft Wilson line in Eq.~\eqref{Yncs}, introduced to regulate the rapidity divergence, which implicitly assumes $\nu_+ \sim k_{ncs}^+ \sim Q q_T/m$.

\section{Resummation of large logarithms} 
\label{sec4}

As illustrated in Eqs.~\eqref{factHQEECmid} and \eqref{factHQEECend}, we have factorized HQ EEC in the regions $1-z \sim m^2/Q^2$ and $1-z \ll m^2/Q^2$ respectively. 
Large logarithms of $m/Q$ and $1-z$ can be automatically resummed by evolving each factorized function in the factorized forms from the factorization scale to its own characteristic scale. 

\subsection{Exponentiation of large logarithms in the region $1-z \sim m^2/Q^2$}
\label{sec41}

Following the factorization theorem in Eq.~\eqref{factHQEECmid} for the region $1-z \sim m^2/Q^2$, the factorized functions satisfy the renormalization group (RG) equations $df/d\ln\mu = \gamma_f^{\mu}\, f$, with the anomalous dimensions
\begin{align}
\gamma_H^{\mu} &= -2 \Gamma_C^q (\as) \ln \frac{\mu^2}{Q^2} + \hat{\gamma}_H,  \\
\gamma_{J_{\mQ}}^{\mu} &= 2\Gamma_C^q (\as) \ln \frac{\nu_+}{q_1^{+}}  + \hat{\gamma}_J,~~
\gamma_{J_{\bmQ}}^{\mu} = 2\Gamma_C^q (\as) \ln \frac{\nu_-}{q_2^{-}}  + \hat{\gamma}_J, \\
\gamma_{S}^{\mu} &= 2 \Gamma_C^q (\as) \ln \frac{\mu^2}{\nu_+ \nu_-} + \hat{\gamma}_S.
\end{align}
Since we perform the RG evolution at next-to-leading logarithmic (NLL) accuracy, we need the first two coefficients in the expansion of the cusp anomalous ~\cite{Korchemsky:1987wg,Korchemskaya:1992je}, $\Gamma_C^q = \sum_{k=0}^{\infty} \Gamma_k^q\, (\as/4\pi)^{k+1}$, which are
\be
\Gamma_0^q = 4C_F,~~\Gamma_1^q = 4 C_F \Bigl[\Bigl(\frac{67}{9} - \frac{\pi^2}{3} \Bigr)C_A - \frac{10}{9} n_f \Bigr]\ ,
\ee
where $C_A =3$ and $n_f$ is the number of active quark flavors. At NLL accuracy the non-logarithmic terms of the anomalous dimensions are needed only at one loop, and they are given by
\be
\hat{\gamma}_H = -6\frac{\as C_F}{2\pi},~~\hat{\gamma}_J = 3\frac{\as C_F}{2\pi},~~\hat{\gamma}_S=0.
\ee

In Eq.~\eqref{factHQEECmid}, the jet functions ($J_{\mQ}^+$, $J_{\bmQ}^-$) and the soft function ($\tilde{S}$) also depend on the rapidity scales $\nu_{\pm}$. At NLL accuracy, the anomalous dimensions governing the $\nu$-evolution, $df/d\ln\nu_{\pm} = \gamma_f^{\nu_{\pm}}\, f$, are
\be
\gamma_{J_{\mQ}}^{\nu_+} = \gamma_{J_{\bmQ}}^{\nu_-} = 2 a_{\Gamma} (\mu, 1/\bar{b}),~~\gamma_S^{\nu_{\pm}} = -2 a_{\Gamma} (\mu,1/\bar{b}),
\ee
where
\be
a_{\Gamma} (\mu_1,\mu_2) = \int^{\mu_1}_{\mu_2} \frac{d\mu}{\mu} \Gamma_C^q (\as (\mu)).
\ee

We define the evolution factors generated by the $\mu$- and $\nu$-anomalous dimensions as
\begin{align}
\ln U_f (\mu_1, \mu_2) = \int^{\mu_1}_{\mu_2} \frac{d\mu}{\mu} \gamma_f^{\mu}\ ,~~
\ln V_f (\nu_1, \nu_2) = \int^{\nu_1}_{\nu_2} \frac{d\nu}{\nu} \gamma_f^{\nu}\ .
\end{align}
Then, at NLL accuracy, the $\mu$-evolution factors between the factorization scale~($\mu_f$) and the characteristic scales~($\mu_h,\mu_j,\mu_s$) are
\begin{align}
\ln U_H (\mu_f, \mu_h) &= -4 S_{\Gamma} (\mu_f,\mu_h) - 2 \ln \frac{\mu_f^2}{Q^2} a_{\Gamma} (\mu_f,\mu_h) + \frac{6C_F}{\beta_0} \ln \frac{\as(\mu_f)}{\as(\mu_h)}\ , \\
\ln U_J^+ (\mu_f,\mu_j;\nu_+)  &= 2\ln \frac{\nu_+}{q_1^+} a_{\Gamma} (\mu_f,\mu_j) - \frac{3C_F}{\beta_0} \ln \frac{\as(\mu_f)}{\as(\mu_j)}\ ,\\
\ln U_J^- (\mu_f,\mu_j;\nu_-)  &= 2\ln \frac{\nu_-}{q_2^-} a_{\Gamma} (\mu_f,\mu_j) - \frac{3C_F}{\beta_0} \ln \frac{\as(\mu_f)}{\as(\mu_j)}\ ,\\
\ln U_S (\mu_f, \mu_s;\nu_{\pm}) &= 4 S_{\Gamma} (\mu_f,\mu_s) +2 \ln \frac{\mu_f^2}{\nu_+\nu_-} a_{\Gamma} (\mu_f,\mu_s)\ ,
\end{align}
where $\beta_0 = (11C_A - 2n_f)/3$ is the leading coefficient of the beta function, and $S_{\Gamma}$ is defined as
\be
S_{\Gamma} (\mu_1,\mu_2) = \int^{\mu_1}_{\mu_2} \frac{d\mu}{\mu} \Gamma_C^q (\as(\mu)) \ln \frac{\mu}{\mu_1}\ .
\ee

The $\nu$-evolution factors between the rapidity factorization scales ($\nu_f^{\pm}$) and the characteristic rapidity scales ($\nu_j^{\pm},\nu_s^{\pm}$) are
\begin{align}
\ln V_J^{\pm} (\nu_f^{\pm}, \nu_j^{\pm} ; \mu) &= 2\ln \frac{\nu_f^{\pm}}{\nu_j^{\pm}} a_{\Gamma}(\mu,1/\bar{b}), \\
\ln V_S^{\pm} (\nu_f^{\pm}, \nu_s^{\pm} ; \mu) &= -2\ln \frac{\nu_f^{\pm}}{\nu_s^{\pm}} a_{\Gamma}(\mu,1/\bar{b}).
\end{align}

For convenience, we write the combined $\mu$- and $\nu_{\pm}$-evolutions as
\begin{align}
U[\nu_1^{\pm},\nu_2^{\pm}] &\equiv U_H (\mu_f, \mu_h) U_J^+ (\mu_f,\mu_j;\nu_1^+) U_J^- (\mu_f,\mu_j;\nu_1^-) U_S (\mu_f, \mu_s;\nu_2^{\pm}), \\
V_+ [\mu_1,\mu_2] &\equiv V_J^+ (\nu_f^{+}, \nu_j^{+} ; \mu_1) V_S^+ (\nu_f^{+}, \nu_s^{+} ; \mu_2), \\
V_- [\mu_1,\mu_2] &\equiv V_J^- (\nu_f^{-}, \nu_j^{-} ; \mu_1) V_S^- (\nu_f^{-}, \nu_s^{-} ; \mu_2),
\end{align}
where the arguments in square brackets denote the rapidity (renormalization) scales held fixed during the $\mu$-($\nu$-)evolution. With these combined evolution factors, the complete RG evolution can be carried out along an arbitrarily chosen path in the $(\mu,\nu)$ plane. For example, if we first perform the $\nu$-evolution at the factorization scale $\mu_f$ and then the $\mu$-evolution, the complete evolution is given by $U[\nu_j^{\pm},\nu_s^{\pm}]\, V_+ [\mu_f, \mu_f]\, V_- [\mu_f, \mu_f]$. Alternatively, if we first perform the $\mu$-evolution at the rapidity factorization scales $\nu_f^{\pm}$ and then the $\nu$-evolution, the complete evolution is given by $V_+ [\mu_j,\mu_s]\, V_- [\mu_j,\mu_s]\, U[\nu_f^{\pm},\nu_f^{\pm}]$. Since the complete evolution is independent of the path, the two results must coincide, and we finally obtain the exponent of the evolution factor as
\begin{align}
\mM_F (\mu_h,\mu_j,\mu_s, \nu_j^{\pm}, \nu_s^{\pm}) &= \ln \Bigl(U[\nu_j^{\pm},\nu_s^{\pm}]\, V_+ [\mu_f, \mu_f]\, V_- [\mu_f, \mu_f]\Bigr) = \ln \Bigl(V_+ [\mu_j,\mu_s]\, V_- [\mu_j,\mu_s]\, U[\nu_f^{\pm},\nu_f^{\pm}]\Bigr) \nnb \\
\label{facMF}
&= 4 S_{\Gamma} (\mu_h, \mu_s) + 2 \ln \frac{\mu_h^2}{Q^2} a_{\Gamma}(\mu_h, \mu_s) - \frac{6C_F}{\beta_0} \ln \frac{\as(\mu_h)}{\as(\mu_j)} \\
&~~~-2 \ln \frac{\nu_j^+ \nu_j^-}{Q^2} a_{\Gamma} (\mu_j, \mu_s) +
2 \ln \frac{\nu_s^+ \nu_s^-}{\nu_j^+ \nu_j^-} a_{\Gamma} (\mu_s, 1/\bar{b}), \nnb
\end{align}
which is independent of $\mu_f$ and $\nu_f^{\pm}$, as it should be. Here we used $q_1^+ q_2^- = Q^2$ in the CM frame, and correspondently we can identify $\nu_j^+ \nu_j^- = \nu_j^2 \sim Q^2$. For the soft scales, we set $\mu_s \sim \nu_s^{\pm} \sim q_T \sim 1/\bar{b}$.

Comparing the factorization theorem in the region $q_T \sim m$, Eq.~\eqref{factHQEECmid}, with the light-quark case in Eq.~\eqref{factEECq}, the only difference lies in the jet functions. However, a finite heavy-quark mass does not alter the UV renormalization behavior as long as $m \lesssim q_T$. Therefore, the HQ EEC in the region $q_T \gtrsim m$ has the same exponentiation factor as in the light-quark case.

\subsection{Exponentiation of large logarithms in the region $1-z \ll m^2/Q^2$}  

In the region $1-z \ll m^2/Q^2$ ($q_T \ll m$), the collinear fluctuations of virtuality $m^2$ can be integrated out, and the HQ EEC jet function is refactorized as $J_{\mQ}^+ = C_{\mQ}\, \mB_{\mQ}^+$, as shown in Eq.~\eqref{refacJ}. The resulting factorization theorem in this region is given in Eq.~\eqref{factHQEECend}.
At NLL accuracy, the anomalous dimensions of the heavy quark function $M(m,\mu) = |C_{\mQ} (m,\mu) |^2$ and the bHQET shape functions $\mB_{\mQ}^{+}$ and $\mB_{\bmQ}^{-}$ are given by
\begin{align}
\gamma_M^{\mu} &= 2 \Gamma_C^q (\as) \ln \frac{\mu^2}{m^2} + 2\frac{\as C_F}{2\pi},  \\
\gamma_{\mB_{\mQ}}^{\mu} &= -2\Gamma_C^q (\as) \ln \frac{q_1^+ \mu }{m \nu_+}  + 2\frac{\as C_F}{2\pi},~~
\gamma_{\mB_{\bmQ}}^{\mu} = -2\Gamma_C^q (\as) \ln \frac{q_2^- \mu }{m \nu_-}  + 2\frac{\as C_F}{2\pi}, \\
\gamma_{\mB_{\mQ}}^{\nu_+} & = \gamma_{\mB_{\bmQ}}^{\nu_-} = 2 a_{\Gamma} (\mu, 1/\bar{b}).
\end{align}
The NLL anomalous dimensions of the usoft function $\tilde{U}$ are the same as those of the soft function $\tilde{S}$ given in Sec.~\ref{sec41}. One can readily check that, with $q_1^+ q_2^- = Q^2$, the sum of the $\mu$-anomalous dimensions of $H$, $M$, $\mB_{\mQ}^+$, $\mB_{\bmQ}^-$ and $\tilde{U}$ vanishes, and so does the sum of the $\nu_{\pm}$-anomalous dimensions. This guarantees that the factorized result in Eq.~\eqref{factHQEECend} is independent of the factorization scales $\mu_f$ and $\nu_f^{\pm}$.

Following the same procedure as in Sec.~\ref{sec41}, i.e., performing the complete RG evolution of each factorized function in Eq.~\eqref{factHQEECend}, we obtain the exponent that resums the large logarithms in the region $1-z \ll m^2/Q^2$. At NLL accuracy it reads
\begin{align}
\mM_L (\mu_h,\mu_m,\mu_r,\mu_u, \nu_r^{\pm}, \nu_u^{\pm};Q,m,b) 
&= 4 S_{\Gamma} (\mu_h, \mu_u) - 4 S_{\Gamma} (\mu_m, \mu_r) + 2 \ln \frac{\mu_h^2}{Q^2} a_{\Gamma}(\mu_h, \mu_u) \nnb \\
\label{facML}
&\hspace{-1.5cm}-2 \ln \frac{\mu_m^2}{m^2} a_{\Gamma}(\mu_m, \mu_r) -2 \ln \frac{\nu_r^+ \nu_r^-}{Q^2} a_{\Gamma} (\mu_r, \mu_u) \\
&\hspace{-1.5cm}+2 \ln \frac{\nu_u^+ \nu_u^-}{\nu_r^+ \nu_r^-} a_{\Gamma} (\mu_u, 1/\bar{b}) - \frac{C_F}{\beta_0} \Bigl(4\ln \frac{\as(\mu_h)}{\as(\mu_r)} + 2 \ln \frac{\as(\mu_h)}{\as(\mu_m)} \Bigr)\ , \nnb 
\end{align}
where $\mu_m \sim m$ is the characteristic scale of the heavy quark function $M$. The characteristic scales of $\mB_{\mQ}^+$ and $\mB_{\bmQ}^-$ are given by Eq.~\eqref{nur}, 
\be
    \mu_r \sim q_T \sim 1/\bar{b},~~ \nu_r^+ \sim \frac{q_1^+}{m\bar{b}}\ ,~~\nu_r^- \sim \frac{q_2^-}{m\bar{b}}\ ,
\ee
where $\nu_r^+ \nu_r^- \equiv \nu_r^2 \sim Q^2/(m^2 \bar{b}^2)$. Since the usoft function has the same structure as the soft function, its canonical scales are chosen as $\mu_u \sim \nu_u^{\pm} \sim q_T \sim 1/\bar{b}$.

Compared with $\mM_F$ in Eq.~\eqref{facMF}, the difference in Eq.~\eqref{facML} arises solely from the refactorization of the jet function in Eq.~\eqref{refacJ}. In particular, the terms $-4 S_{\Gamma} (\mu_m, \mu_r) -2 \ln (\mu_m^2/m^2)\, a_{\Gamma}(\mu_m, \mu_r)$ describe the evolution between $\mu_m \sim m$ and $\mu_r \sim q_T$, and thereby resum the large logarithms of $m/q_T \sim m\bar{b}$, which are left unresummed in $\mM_F$ and become important for $q_T \ll m$. Indeed, if we set $\mu_m = \mu_r =\mu_j$, $\nu_r^{\pm} = \nu_j^{\pm}$, $\mu_u = \mu_s$ and $\nu_u^{\pm} = \nu_s^{\pm}$, $\mM_L$ reduces to $\mM_F$.

\section{Full description of the HQ EEC in the large $z$ region}
\label{sec5}

To describe the HQ EEC over the entire large $z$ region, the resummed results for $1-z \gtrsim m^2/Q^2$ and $1-z \ll m^2/Q^2$ must be combined. In addition, nonperturbative contributions arising from the region $1-z \sim \Lambda^2_{\rm QCD}/Q^2~(q_T \sim \Lambda_{\rm QCD})$ have to be taken into account.

\subsection{HQ EEC in the full large $z$ region}
\label{sec51}

We first note that the factorization theorem~(Eq.~\eqref{factHQEECmid} in Sec.~\ref{sec31}) and the resummed result~(Eq.~\eqref{facMF} in Sec.~\ref{sec41}) obtained for $1-z \sim m^2/Q^2$ remain valid without modification in the region $1\gg 1-z \gg m^2/Q^2~(Q\gg q_T\gg m)$. Since the soft function is independent of $m$ at leading power, the heavy quark mass enters only through the HQ jet functions $J_{\mQ}^{\pm}$. As shown in Eqs.~\eqref{JQnlo} and \eqref{mb0}, in the limit $mb \to 0$ with $b\sim 1/q_T$, the logarithms of $m\bar{b}$ cancel and $J_{\mQ}^+$ reduces to the massless jet function $J_q^+$, with the remaining mass dependence suppressed by $\mO(m^2b^2) \sim \mO(m^2/q_T^2)$. Hence no large logarithms of $q_T/m$ arise, and no further refactorization or resummation is needed. The only difference is that, for $1-z \gg m^2/Q^2$, the mass effects become subleading power corrections, whereas the result for $1-z \sim m^2/Q^2$ retains them to all orders in $m/q_T$.

As $1-z$ decreases below $m^2/Q^2$~($q_T \ll m$), the HQ EEC jet function is refactorized as shown in Eq.~\eqref{refacJ}, and the large logarithms are resummed by the exponentiation factor $\mM_L (\mu_h,\mu_m,\mu_r,\mu_u, \nu_r^{\pm}, \nu_u^{\pm})$ in Eq.~\eqref{facML}. To describe the entire large $z$ region, this result must be connected continuously to the result for $1-z \gtrsim m^2/Q^2$. We achieve this in $b$ space by employing $\mM_L$ for all values of $\bar{b}$ and letting its scales interpolate between the two regions. As shown at the end of the previous section, $\mM_L$ reduces to $\mM_F$ once its scales are set equal to the corresponding scales in $\mM_F$. We therefore modify the scales $\mu_m$ and $\nu_r~(=\sqrt{\nu_r^+ \nu_r^-})$ such that they take their canonical values for $\bar{b} \gtrsim 1/m$, while they coincide with the jet scales $\mu_j$ and $\nu_j~(=\sqrt{\nu_j^+ \nu_j^-})$ for $\bar{b} \lesssim 1/m$~($1-z \gtrsim m^2/Q^2$):
\begin{align}
\label{scalestar}
\mu_m^* (b) =
\begin{cases}
m & (\bar{b} \geq 1/m) \\
1/\bar{b} & (\bar{b} < 1/m)
\end{cases},
~~~
\nu_r^* (b) = \begin{cases}
Q/(m\bar{b}) & (\bar{b} \geq 1/m) \\
Q & (\bar{b} < 1/m)
\end{cases}.
\end{align}
These scales are continuous at $\bar{b} = 1/m$, and $\mu_m^*$ can be written compactly as $\mu_m^* = \max(m, \mu_r)$ with $\mu_r = 1/\bar{b}$.
The other scales need no modification: their canonical choices, $\mu_r \sim \mu_u \sim \nu_u \sim 1/\bar{b}$, coincide with those of $\mu_j$, $\mu_s$ and $\nu_s$ in the region $1-z \gtrsim m^2/Q^2$, where $\nu_u \equiv \sqrt{\nu_u^+ \nu_u^-}$. Since they are not different scales, in the following we do not distinguish $(\mu_j,\mu_s,\nu_s)$ from $(\mu_r,\mu_u,\nu_u)$, and only the rapidity scale of the jet function, $\nu_j = Q$, is kept as a separate scale. Consequently, for $\bar{b} < 1/m$, $\mM_L$ evaluated with the scales in Eq.~\eqref{scalestar} reproduces $\mM_F (\mu_h,\mu_r,\mu_u,\nu_j,\nu_u)$.

Combining these ingredients, we obtain the HQ EEC in the full large $z$ region at NLL$'$ accuracy, i.e., NLL resummation supplemented by the NLO fixed-order corrections:
\begin{align}
  \frac{1}{\sigma_0} \frac{d\Sigma_{\mQ}(z\to 1)}{dz} &\equiv \frac{d\bar{\Sigma}_{\mQ}(z\to 1)}{dz} =  \pi Q^2
  \int \frac{db}{4\pi}\, b J_0 (b Q\sqrt{1-z})  \exp\bigl[\mM_{\rm{NP}}(b,b_*) \bigr] \nnb \\
  \label{FLHQEEC}
   &\hspace{-1cm}\times \Bigl\{
   \exp\bigl[\mM_L (\mu_h,\mu_m^*,\mu_r,\mu_u, \nu_r^{*}, \nu_u;Q,m,b_*) \bigr]
   H(Q,\mu_h) M(m,\mu_m^*)  \\
   & \hspace{-1cm}\times \mR_{\mQ} (Q,m,b, \mu_r, \nu_r^*)\, \tilde{U}(b,\mu_u, \nu_u) +  \exp\bigl[\mM_F (\mu_h,\mu_r,\mu_u, \nu_j, \nu_u;Q,b_*)\bigr] \Delta(m,b)
   \Bigr\}\ , \nnb
\end{align}
where $\mR_{\mQ}$ is the NLO result for the product $\mB_{\mQ}^+ \mB_{\bar{\mQ}}^-$, and $\mM_{\rm NP}$ is the nonperturbative factor, which becomes important as $1/\bar{b} \sim q_T$ approaches $\Lambda_{\rm QCD}$ and will be discussed in Sec.~\ref{sec52}. The first term in the curly bracket is the endpoint factorization of Eq.~\eqref{factHQEECend} extended to all $\bar{b}$ through the scales of Eq.~\eqref{scalestar}. Since we work at NLL$'$ accuracy, the product of the fixed-order functions in this term is expanded to $\mO(\as)$,
\be
\label{FOexp}
H\, M\, \mR_{\mQ}\, \tilde{U} \ \to\ 1 + H^{(1)}(Q,\mu_h) + M^{(1)}(m,\mu_m^*) + \mR_{\mQ}^{(1)} + \tilde{U}^{(1)}\ ,
\ee
where the superscript $(1)$ denotes the $\mO(\as)$ term of each function. The second term, $e^{\mM_F} \Delta$, with $\Delta$ given in Eq.~\eqref{Delta} below, must be included in order for Eq.~\eqref{FLHQEEC} to reproduce the $\rm SCET_M$ result of Eq.~\eqref{factHQEECmid} for $\bar{b} < 1/m$. In this region $\mM_L = \mM_F$, and with $\Delta$ the curly bracket in Eq.~\eqref{FLHQEEC} becomes
\[
\exp\bigl[\mM_F (\mu_h,\mu_r,\mu_u, \nu_j, \nu_u;Q,b_*)\bigr] \Bigl[ 1 + H^{(1)}(Q,\mu_h) + J_{\mQ}^{+(1)} + J_{\bar{\mQ}}^{-(1)} + \tilde{S}^{(1)} \Bigr]\ ,
\]
where the HQ EEC jet functions and the soft function are evaluated at their characteristic scales, $(\mu_r,\nu_j)$ and $(\mu_u,\nu_u)$, respectively.

For large $b$, the characteristic scales $\mu_r$, $\mu_u$ and $\nu_u$, which scale as $1/\bar{b}$, approach $\Lambda_{\rm QCD}$, so that both the exponentiation factors and the coupling $\as$ evaluated at these scales run into the Landau pole. To avoid this, we adopt the $b_*$ prescription of Ref.~\cite{Collins:1984kg} and introduce
\be
\label{bstar}
b_* = \frac{b}{\sqrt{1+b^2/b_{\rm{max}}^2}}\ ,
\ee
which reduces to $b$ for $b \ll b_{\rm max}$ and approaches $b_{\rm max}$ as $b \to \infty$. Accordingly, all the $b$ dependence of $\mM_L$ and $\mM_F$ in Eq.~\eqref{FLHQEEC}, including that of the characteristic scales, is replaced by $b_*$; e.g., $\mu_r = \mu_u = \nu_u = 1/\bar{b}_*$ with $\bar{b}_* \equiv b_* e^{\gamma_E}/2$, which freeze at $1/\bar{b}_{\rm max}$ with $\bar{b}_{\rm max} \equiv b_{\rm max} e^{\gamma_E}/2$. Likewise, $\as$ in the NLO functions $\mR_{\mQ}$, $\tilde{U}$ and $\Delta$ is evaluated at the $b_*$-dependent scales. On the other hand, the explicit $b$ dependence of the NLO functions needs no such modification, because they remain stable at large $b$. Indeed, in Eq.~\eqref{FLHQEEC} the NLO expressions for $\mR_{\mQ}$ and $\tilde{U}$ read
\begin{align}
\label{RQ1}
\mR_{\mQ}^{(1)} &= \frac{\as (\mu_r(b_*) )C_F}{2\pi} \Biggl[ 2\Bigl(\ln\frac{\nu_r^2(b)}{Q^2} +1\Bigr) \ln \bar{b}^2 \mu_r^2(b)   -  \ln^2 \frac{\mu_r^2(b)}{m^2} +  \ln^2 m^2 \bar{b}^2 + \frac{\pi^2}{6} \Biggr]\ ,
\\
\label{U1}
\tilde{U}^{(1)} & =\frac{\as(\mu_u(b_*)) C_F}{2\pi} \Bigl[\Bigl(\ln \bar{b}^2\mu_u^2(b) - 2\ln\bar{b}^2 \nu_u^2(b) \Bigr) \ln \bar{b}^2 \mu_u^2(b) - \frac{\pi^2}{6} \Bigr]\ ,
\end{align}
where the scales in the logarithms are $\mu_{r,u}(b) = \kappa_{r,u}/\bar{b}$, $\nu_u(b) = 1/\bar{b}$ and $\nu_r(b) = \nu_r^*(b)$, with $\kappa_{r,u} =1$ for the default choice. For $\bar{b} \geq 1/m$, where $\nu_r(b) = Q/(m\bar{b})$, the logarithms of $m\bar{b}$ cancel in Eq.~\eqref{RQ1} as in Eq.~\eqref{minlog}, and the square brackets become independent of $b$,
\be
\label{RUconst}
\mR_{\mQ}^{(1)} = \frac{\as (\mu_r(b_*) )C_F}{2\pi} \Bigl[ 2 \ln \kappa_r^2 - \ln^2 \kappa_r^2 + \frac{\pi^2}{6} \Bigr]\ ,~~~
\tilde{U}^{(1)}  =\frac{\as(\mu_u(b_*)) C_F}{2\pi} \Bigl[\ln^2 \kappa_u^2 - \frac{\pi^2}{6} \Bigr]\ .
\ee
In particular, for the default scales we have $\mR_{\mQ}^{(1)} + \tilde{U}^{(1)} = 0$.

In Eq.~\eqref{FLHQEEC}, $\Delta(m,b)$ represents the difference of the NLO fixed-order corrections between the factorized results for $1-z \gtrsim m^2/Q^2$ and $1-z \ll m^2/Q^2$.
Since the hard function is common to both and the NLO expression of $\tilde{S}$ for $1-z \gtrsim m^2/Q^2$ is the same as that of $\tilde{U}$, $\Delta$ is given by
\begin{align}
\label{Delta}
\Delta(m,b) &= J_{\mQ}^{+(1)} + J_{\bar{\mQ}}^{-(1)} - [M^{(1)} + \mR_{\mQ}^{(1)}] \nnb \\
&= \frac{\as (\mu_r(b_*) )C_F}{\pi} \Bigl[ \frac{11}{6}\ln m^2 \bar{b}^2 - \frac{1}{2} \ln^2 m^2 \bar{b}^2 + \frac{8}{3} K_0 (mb) - mb K_1(mb) \\
&\hspace{1.5cm}+ f_0 (mb)+ f_1(mb) -\frac{67}{18} - \frac{\pi^2}{6}\Bigr]\ , \nnb
\end{align}
where $f_{0,1}(mb)$ have been introduced in Eqs.~\eqref{f0} and \eqref{f1}. Note that the dependences on $\mu$ and $\nu_{\pm}$ cancel in Eq.~\eqref{Delta}: the products $J_{\mQ}^+ J_{\bar{\mQ}}^-$ and $M \mB_{\mQ}^+ \mB_{\bar{\mQ}}^-$ obey the same RG equations, so that their NLO terms share the same logarithms of $\mu$ and $\nu_{\pm}$. Hence, apart from the overall coupling, $\Delta$ is a function of $mb$ only, and multiplying it by an evolution factor does not spoil the independence of Eq.~\eqref{FLHQEEC} of the factorization scales.

Because $\Delta$ originates from the $\rm SCET_M$ description, which is valid in the broader region $1-z \gtrsim m^2/Q^2$, in Eq.~\eqref{FLHQEEC} it is accompanied by the exponentiation factor $\mM_F$ of that region. For $\bar{b} < 1/m$ this choice is immaterial, since $\mM_L = \mM_F$ there. For $\bar{b} \geq 1/m$, on the other hand, the two factors differ by the evolution between $\mu_m \sim m$ and $\mu_r \sim 1/\bar{b}$, and multiplying $\Delta$ by $e^{\mM_L}$ instead would assume that the power-suppressed terms in $\Delta$ obey the same evolution as the leading-power bHQET functions, which has not been established. The difference between the two choices is beyond NLL$'$ accuracy and is power suppressed where the logarithms of $m\bar{b}$ are large. Numerically, for the $b$ quark at $Q = m_Z$ it amounts to at most about $6\%$ near the peak of the distribution.

The role of $\Delta$ differs in the two regions. For $\bar{b} < 1/m$, as shown below Eq.~\eqref{FOexp}, $\Delta$ converts $M^{(1)} + \mR_{\mQ}^{(1)}$ into $J_{\mQ}^{+(1)} + J_{\bar{\mQ}}^{-(1)}$, so that Eq.~\eqref{FLHQEEC} retains the full mass dependence of the HQ EEC jet functions at NLO. In this region the logarithms $\ln m^2\bar{b}^2$ in $\Delta$, which grow as $mb \to 0$, are precisely those needed to cancel the logarithms of $\mu_m^*/m = 1/(m\bar{b})$ in $M^{(1)}(m,\mu_m^*)$, such that Eq.~\eqref{FLHQEEC} approaches the massless result as $mb \to 0$.

For $\bar{b} \geq 1/m$, $\Delta$ accounts for the mass effects that are power suppressed in the factorization theorem of Eq.~\eqref{factHQEECend}. As $mb \to \infty$, $K_0(mb)$ and $mb K_1(mb)$ vanish exponentially, and the large-$mb$ behaviors of $f_0$ and $f_1$ cancel all the logarithmic and constant terms in the square bracket of Eq.~\eqref{Delta}. Numerically we find
\be
\label{Deltaasym}
\Delta(m,b) \xrightarrow{mb \gg 1} -\frac{3\as(\mu_r(b_*)) C_F}{mb} + \mO\Bigl(\frac{1}{m^2b^2}\Bigr)\ ,
\ee
i.e., $\Delta$ is a power correction of $\mO(1/mb) \sim \mO(q_T/m)$ and vanishes in the limit $mb \to \infty$. This is a nontrivial check of the refactorization in Eq.~\eqref{refacJ} at NLO; at leading power in $1/(mb)$, the HQ EEC jet functions computed in $\rm SCET_M$ coincide with $C_{\mQ}\, \mB_{\mQ}^{\pm}$, including the non-logarithmic terms.

As a consequence, $\Delta$ remains stable in the large $b$ region. With the $b_*$ prescription, the only $b_{\rm max}$ dependence of $\Delta$ enters through the coupling, which freezes at $\as(1/\bar{b}_{\rm max})$, whereas the bracket in Eq.~\eqref{Delta} decreases as $1/(mb)$. Thus $\Delta \to 0$ as $b \to \infty$ irrespective of the choice of $b_{\rm max}$, and $\Delta$ requires neither a further modification against the Landau pole nor its own nonperturbative factor. The behavior of Eq.~\eqref{FLHQEEC} in the nonperturbative region $q_T \sim \Lambda_{\rm QCD}$ is then governed by the endpoint factorization in Eq.~\eqref{factHQEECend}, i.e., by $\mM_L$, $M$, $\mR_{\mQ}$, $\tilde{U}$ and $\mM_{\rm NP}$, which justifies the treatment of the nonperturbative effects in the next subsection.

\begin{figure}[t]
\centering
\includegraphics[width=\linewidth]{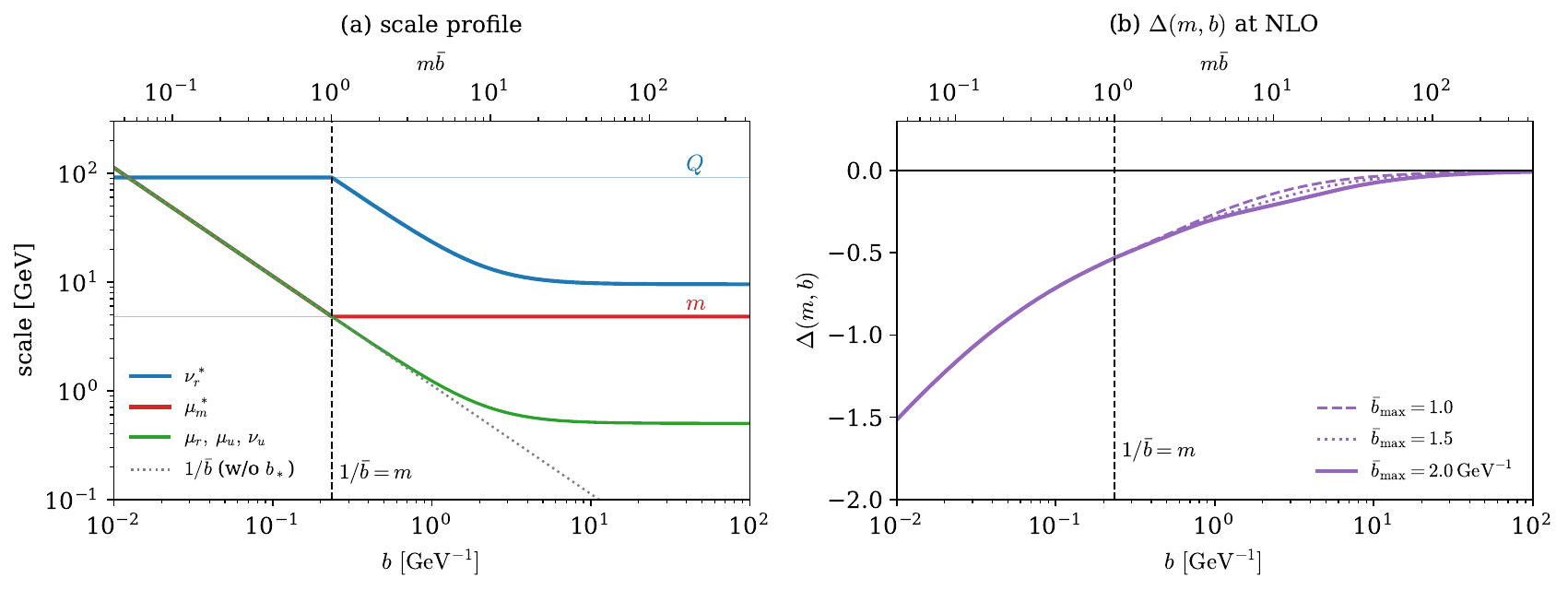}
\caption{\label{fig:scaledelta}
Ingredients of Eq.~\eqref{FLHQEEC} for the $b$ quark with $m = m_b = 4.8$~GeV at $Q = m_Z$.
(a)~Scale profile of Eq.~\eqref{scalestar} as a function of $b$ with the $b_*$ prescription of Eq.~\eqref{bstar} ($\bar{b}_{\rm max} = 2~\mathrm{GeV}^{-1}$): $\nu_r^*$ (blue), $\mu_m^*$ (red), and the canonical scales $\mu_r = \mu_u = \nu_u = 1/\bar{b}_*$ (green). The gray dotted line denotes $1/\bar{b}$ without the $b_*$ prescription. For $\bar{b} < 1/m$, $\mu_m^*$ and $\nu_r^*$ coincide with the jet scales $\mu_j = 1/\bar{b}$ and $\nu_j = Q$ of $\mM_F$, while for $\bar{b} \geq 1/m$ they take the canonical values $m$ and $Q/(m\bar{b})$.
(b)~$\Delta(m,b)$ of Eq.~\eqref{Delta} with $\as(1/\bar{b}_*)$ for $\bar{b}_{\rm max} = 1.0$ (dashed), $1.5$ (dotted) and $2.0~\mathrm{GeV}^{-1}$ (solid). $\Delta$ vanishes as $-3\as C_F/(mb)$ for $m\bar{b} \gg 1$, independently of $b_{\rm max}$.
In both panels the vertical dashed line indicates $1/\bar{b} = m$ ($b \simeq 0.23~\mathrm{GeV}^{-1}$), and the upper axis shows $m\bar{b}$.}
\end{figure}

In Fig.~\ref{fig:scaledelta}, we illustrate these features for the $b$ quark with $m = m_b = 4.8$~GeV at $Q = m_Z$. Figure~\ref{fig:scaledelta}(a) shows the scale profile of Eq.~\eqref{scalestar}: $\mu_m^*$ and $\nu_r^*$ follow the jet scales $\mu_j = 1/\bar{b}$ and $\nu_j = Q$ for $\bar{b} < 1/m$, and switch continuously to their canonical values $m$ and $Q/(m\bar{b})$ at $\bar{b} = 1/m$. Figure~\ref{fig:scaledelta}(b) shows $\Delta(m,b)$ from $b \to 0$ to the large $b$ region. $\Delta$ increases monotonically with $b$ and approaches zero for $m\bar{b} \gg 1$ as given in Eq.~\eqref{Deltaasym}, and its dependence on $b_{\rm max}$ is mild.

To summarize, Eq.~\eqref{FLHQEEC} provides a single expression for the HQ EEC over the whole large $z$ region. For $1-z \gtrsim m^2/Q^2$, it reproduces the NLL$'$ result based on the $\rm SCET_M$ factorization with the full mass dependence at NLO. For $1-z \ll m^2/Q^2$, it additionally resums the large logarithms of $m\bar{b}$ and reduces to the endpoint factorization of Eq.~\eqref{factHQEECend}, supplemented by the power corrections of $\mO(q_T/m)$ contained in $\Delta$. The transition between the two regions at $\bar{b} = 1/m$ is continuous, and no ingredient other than $\mM_{\rm NP}$ is sensitive to the region $q_T \sim \Lambda_{\rm QCD}$.

\subsection{Nonperturbative contribution for the region $1-z \sim \Lambda_{\rm QCD}^2/Q^2$}
\label{sec52}

In the ultimate endpoint region, $1-z \sim \Lambda_{\rm QCD}^2/Q^2$, nonperturbative effects become dominant in the factorized functions $\mB_{\mQ}^+$, $\mB_{\bar{\mQ}}^-$, and $\tilde{U}$ of Eq.~\eqref{factHQEECend}. To describe them, let us consider the combination of the factorized functions,
\be
\phi(\bb,\mu) \equiv \mB_{\mQ}^+ (\bl{b},m, \mu, \nu_+;q_1^+) \mB_{\bar{\mQ}}^- (\bl{b},m, \mu,\nu_-;q_2^-) \tilde{U}(\bl{b}, \mu, \nu_+, \nu_-).
\ee
At a scale $\mu_0$ slightly above $\Lambda_{\rm QCD}$, the combination $\phi(\bb,\mu_0)$ plays a dominant role in describing the nonperturbative effects.
After the rapidity scale evolution (employing the $b_*$ prescription), $\phi(\bb,\mu_0)$ can be written as
\begin{align}
\phi(\bb,\mu_0) = \Bigl(\frac{\nu_u^2}{\nu_r^2}\Bigr)^{2a_{\Gamma} (\mu_0,1/\bar{b}_*)} \varphi(\bb,\mu_0) = \Bigl(\frac{m^2}{Q^2}\Bigr)^{2a_{\Gamma} (\mu_0,1/\bar{b}_*)} \varphi(\bb,\mu_0),
\end{align}
where
\be
\varphi(\bb,\mu_0) = \mB_{\mQ}^+ (\bl{b},m, \mu_0, \nu_r^+;q_1^+) \mB_{\bar{\mQ}}^- (\bl{b},m, \mu_0,\nu_r^-;q_2^-) \tilde{U}(\bl{b}, \mu_0, \nu_u^+, \nu_u^-),
\ee
and we have set $\nu_r^+ \nu_r^- = \nu_r^2 = Q^2/(m^2\bar{b}^2)$ and $\nu_u^+ \nu_u^- = \nu_u^2 = 1/\bar{b}^2$.

$\phi(\bb,\mu_f)$ at a factorization scale $\mu_f$ much larger than $\mu_0$ can be obtained perturbatively by evolving $\phi(\bb,\mu_0)$. At NLL accuracy, it reads
\be
\phi(\bb,\mu_f) = \Bigl(\frac{m^2}{Q^2}\Bigr)^{2a_{\Gamma} (\mu_f,\mu_0)} \exp\Bigl[-\frac{4C_F}{\beta_0} \ln \frac{\alpha_s (\mu_f)}{\as(\mu_0)} \Bigr]\phi(\bb,\mu_0).
\ee
If we set $\mu_0 = 1/\bar{b}_*$, $\phi(\bb,\mu_0)$ becomes $\varphi(\bb,1/\bar{b}_*)$ and the remaining perturbative evolution is already contained in the exponentiation factor $\mM_L$ of Eq.~\eqref{facML} (and Eq.~\eqref{FLHQEEC}).
Therefore, consistently with the scale dependence and the RG evolution, we isolate the genuinely nonperturbative part as
$\phi(\bb,1/\bar{b}_*)$, which enters Eq.~\eqref{FLHQEEC} as
\be
\phi(\bb,1/\bar{b}_*) = \exp\bigl[\mM_{\rm NP} (b,b_*) \bigr].
\ee
Phenomenologically, we choose a simple model,
\be
\label{MNP}
\mM_{\rm NP} (b,b_*) = - a \Bigl(1-\frac{b}{b_*}\Bigr)^2\ ,
\ee
which vanishes as $b^4$ for $b \ll b_{\rm max}$, so that it does not modify the perturbative region, and behaves as $-a\, b^2/b_{\rm max}^2$ for $b \gg b_{\rm max}$. The model thus involves two parameters, $b_{\rm max}$ and $a$. As default values we take
\be
\label{NPdefault}
\bar{b}_{\rm max} = \frac{e^{\gamma_E}}{2}\, b_{\rm max} = 2~\mathrm{GeV}^{-1}\quad ~(b_{\rm max} \simeq 2.25~\mathrm{GeV}^{-1})\ ,~~~a = 1\ ,
\ee
for which the scales $\mu_r$, $\mu_u$ and $\nu_u$ freeze at $1/\bar{b}_{\rm max} = 0.5$~GeV. The dependence of our results on these parameters is examined in the next subsection.

\subsection{Numerical Results}
\label{sec53}

We now present numerical results based on Eq.~\eqref{FLHQEEC} for the $b$ quark with $m = m_b = 4.8$~GeV. We use the two-loop running coupling with $\as(m_Z) = 0.118$ and with the flavor thresholds at the heavy quark masses, and express the results in terms of the angle $\theta$ between the two detected particles,
\be
\frac{d\bar{\Sigma}}{d\theta} = \frac{\sin\theta}{2}\, \frac{d\bar{\Sigma}}{dz}\ ,~~~z = \frac{1-\cos\theta}{2}\ ,
\ee
so that the back-to-back limit corresponds to $\theta \to \pi$ and $q_T = Q\sqrt{1-z} = Q\cos(\theta/2)$. The Fourier--Bessel transform in Eq.~\eqref{FLHQEEC} is performed with the Ogata quadrature~\cite{Ogata:2005,Kang:2019ctl}. Since the integrand has a kink at $\bar{b} = 1/m$, a sufficiently large number of quadrature nodes is required for $q_T \gtrsim m$; we use $120$ nodes, for which the results are stable at the per-mille level over the range of $\theta$ considered here.

To estimate the perturbative uncertainty, we vary the characteristic scales $\mu_h$, $\mu_m^*$, $\mu_r$ and $\mu_u$ by factors $\kappa_i \in \{1/2,\,2\}$ around their default values. For the low scales, a naive rescaling $\mu_{r,u} \to \kappa_{r,u}/\bar{b}_*$ is not viable: with $\kappa_{r,u} = 1/2$ and the default value of $\bar{b}_{\rm max}$ the scales would freeze at $0.25$~GeV, below the Landau pole of the two-loop coupling. We therefore vary them as
\be
\label{profile}
\mu_h = \kappa_h\, Q\ ,~~~
\mu_{r,u}(b) = \frac{\kappa_{r,u}}{\bar{b}_*(b;\kappa_{r,u} b_{\rm max})} = \sqrt{\frac{\kappa_{r,u}^2}{\bar{b}^2} + \frac{1}{\bar{b}_{\rm max}^2}}\ ,~~~
\mu_m^*(b) = \max \bigl( \kappa_m\, m,\, \mu_r(b) \bigr)\ ,
\ee
where $\bar{b}_*(b;b_{\rm max})$ denotes $\bar{b}_*$ of Eq.~\eqref{bstar} with the indicated value of $b_{\rm max}$. For $\kappa_i = 1$ these reduce to the default scales of Sec.~\ref{sec51}. With Eq.~\eqref{profile}, $\mu_{r,u}$ are rescaled by $\kappa_{r,u}$ in the perturbative region $b \ll b_{\rm max}$, while they always freeze at $1/\bar{b}_{\rm max}$ for $b \gg b_{\rm max}$. Moreover, $\mu_m^*$ follows $\mu_r$ wherever $\mu_r > \kappa_m m$, as it should, since for $\bar{b} \lesssim 1/m$ both represent one and the same jet scale, and varying them independently would generate spurious large logarithms of $m\bar{b}$. In the NLO functions, the coupling is evaluated at the scales of Eq.~\eqref{profile}, and their logarithms are given by Eqs.~\eqref{RQ1}--\eqref{RUconst} with $\mu_{r,u}(b) = \kappa_{r,u}/\bar{b}$. We do not vary the rapidity scales $\nu_r^*$ and $\nu_u$ separately, because for the default values of $\mu_r$ and $\mu_u$ the result is independent of them. For each scale we take the larger of the deviations obtained with $\kappa_i = 2$ and $\kappa_i = 1/2$, and add the four deviations in quadrature.

\begin{figure}[t]
    \centering
    \includegraphics[width=1\linewidth]{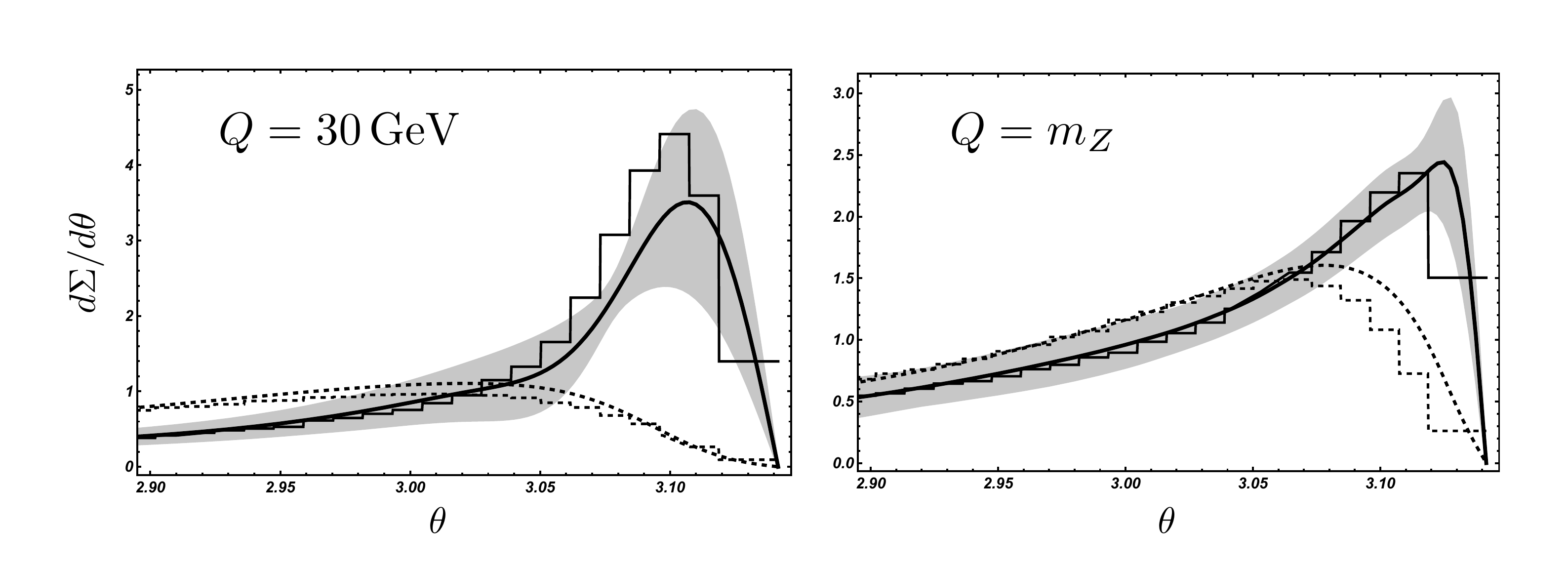}
    \caption{\label{fig:eec-plot}
    The $b$ quark EEC in the back-to-back region for $e^+e^-$ annihilation at $Q = 30$~GeV (left panel) and $Q = m_Z$ (right panel), obtained from Eq.~\eqref{FLHQEEC} with $\bar{b}_{\rm max} = 2~\mathrm{GeV}^{-1}$ and $a = 1$. The solid curves are the $b$ quark results, and the gray bands show the scale uncertainty obtained with Eq.~\eqref{profile}. The dashed curves are the corresponding results for a massless quark. The step curves are from the Monte Carlo simulation (PYTHIA~8.3) for the $b$ quark (solid) and the light quarks (dashed).}
\end{figure}

In Fig.~\ref{fig:eec-plot}, we show the $b$ quark EEC in the back-to-back region at $Q = 30$~GeV and  $Q = m_Z$, together with the result for a massless quark, which is obtained from Eq.~\eqref{factEECq} with the exponentiation factor $\mM_F$ and the NLO functions in Eqs.~\eqref{Hnlo}--\eqref{Snlo}. At $Q = m_Z$, for $q_T \gtrsim m$ ($\theta \lesssim 3.04$) the $b$ quark result lies below the massless one by about $15$--$20\%$, reflecting the mass dependence of the HQ EEC jet functions. The two results cross at $\theta \simeq 3.07$ ($q_T \simeq 3.3$~GeV), and toward the endpoint the $b$ quark EEC rises well above the massless result. It has a peak of height $2.4$ at $\theta \simeq 3.124$ ($q_T \simeq 0.8$~GeV), whereas the massless result has a broader and lower peak of height $1.6$ at $\theta \simeq 3.08$ ($q_T \simeq 2.9$~GeV). This behavior is a manifestation of the dead-cone effect: for $q_T \ll m$ the collinear radiation from the heavy quark is suppressed, which weakens the Sudakov suppression in the endpoint region. We analyze this effect in detail in Sec.~\ref{sec6}. The effect is more pronounced at $Q = 30$~GeV, where the whole range shown in the figure corresponds to $q_T < m$ and the peak of the $b$ quark EEC reaches a height of $3.5$ at $\theta \simeq 3.11$ ($q_T \simeq 0.5$~GeV).

The scale uncertainty of the $b$ quark result at $Q = m_Z$ is $\pm (13$--$28)\%$ over the range shown: it is smallest, about $\pm 13\%$, for $3.05 \lesssim \theta \lesssim 3.12$, and grows to $\pm 28\%$ at $\theta = 2.9$, where the variations of $\mu_m^*$ and $\mu_r$ dominate, and to a similar size at the very endpoint, where the variation of $\mu_r$ in $\mR_{\mQ}^{(1)}$ of Eq.~\eqref{RUconst} is not compensated by the frozen evolution factor. At $Q = 30$~GeV the uncertainty is larger, about $\pm (30$--$40)\%$ around the peak.

The step curves in Fig.~\ref{fig:eec-plot} are the results of  Monte Carlo simulations using PYTHIA~8.3~\cite{Pythia8_3} with hadronization turned on. For the $b$ quark at $Q = m_Z$, they agree with our results within the scale uncertainty, both in the tail and around the peak. At $Q = 30$~GeV the agreement is good in the tail, while the simulation gives a higher and somewhat broader peak, exceeding our uncertainty band on the rising side of the peak. For the light quarks, the agreement is good for $\theta \lesssim 3.06$ at $Q = m_Z$, while closer to the endpoint our massless result lies above the simulation.

Some remarks on the massless result are in order. For the massless quark, the NLO correction to the EEC jet functions in Eq.~\eqref{Jqnlo} contains the large negative constant $2-2\pi^2/3$ multiplied by $\as(\mu_j)$ with $\mu_j \sim 1/\bar{b}_*$, so that the fixed-order factor becomes negative once $\as(1/\bar{b}_*) \gtrsim 0.5$, i.e., for $1/\bar{b}_* \lesssim 0.9$~GeV. A smaller value, $\bar{b}_{\rm max} \simeq 1~\mathrm{GeV}^{-1}$, would therefore be more appropriate for the massless quark. In Fig.~\ref{fig:eec-plot} we nevertheless use the same value $\bar{b}_{\rm max} = 2~\mathrm{GeV}^{-1}$ as for the $b$ quark, in order to compare the two results on the same footing. The massless curves very close to the endpoint should thus be regarded as illustrative. No such problem arises for the $b$ quark: for $\bar{b} \geq 1/m$ the non-logarithmic NLO correction resides in $M^{(1)}(m,\mu_m^*)$ and is multiplied by $\as(m)$, while $\mR_{\mQ}^{(1)} + \tilde{U}^{(1)}$ vanishes for the default scales, so that the fixed-order factor stays positive and of order one for all $b$.

\begin{figure}[t]
    \centering
    \includegraphics[width=1\linewidth]{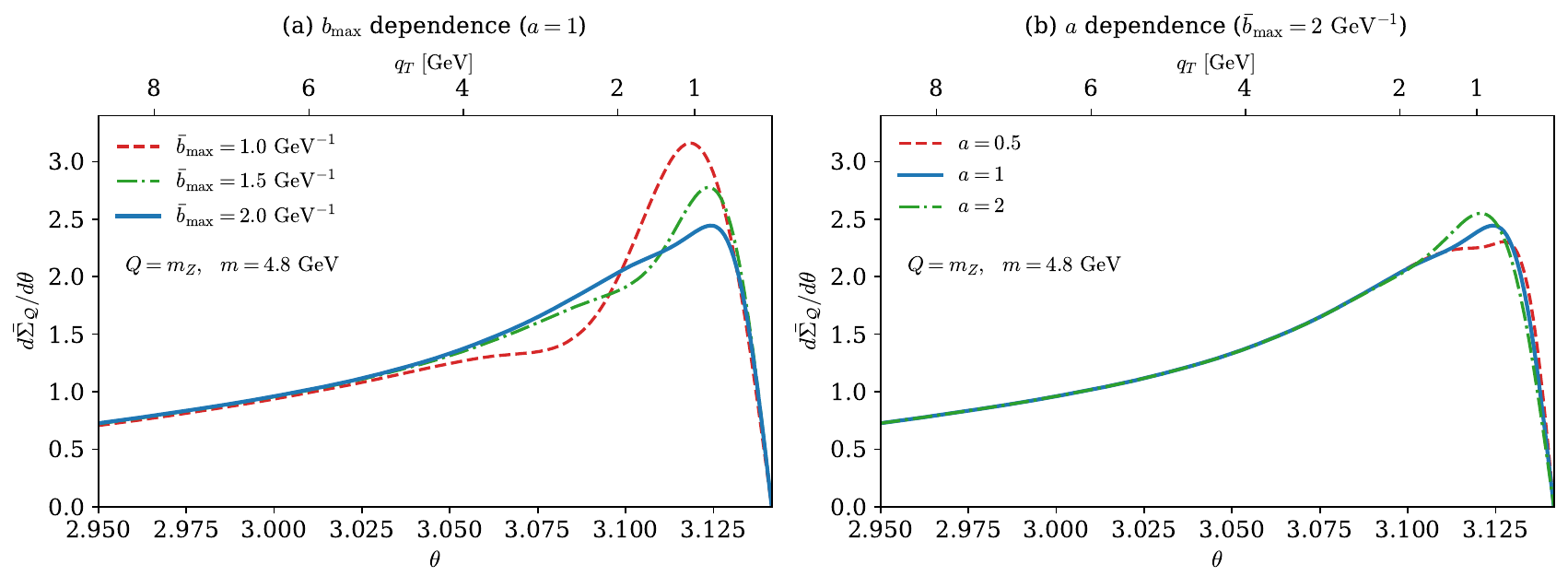}
    \caption{\label{fig:eecnp}
    Dependence of the $b$ quark EEC at $Q = m_Z$ on the parameters of the nonperturbative model in Eq.~\eqref{MNP}.
    (a)~$\bar{b}_{\rm max} = 1.0$ (dashed), $1.5$ (dash-dotted) and $2.0~\mathrm{GeV}^{-1}$ (solid) with $a = 1$.
    (b)~$a = 0.5$ (dashed), $1$ (solid) and $2$ (dash-dotted) with $\bar{b}_{\rm max} = 2~\mathrm{GeV}^{-1}$.
    The upper axes show $q_T = Q\cos(\theta/2)$.}
\end{figure}

Finally, in Fig.~\ref{fig:eecnp} we examine the dependence of the $b$ quark EEC at $Q = m_Z$ on the parameters of the nonperturbative model. Figure~\ref{fig:eecnp}(a) shows the results for $\bar{b}_{\rm max} = 1.0$, $1.5$ and $2.0~\mathrm{GeV}^{-1}$ with $a = 1$, for which the low scales freeze at $1.0$, $0.67$ and $0.5$~GeV, respectively. For $\theta \lesssim 3.0$ ($q_T \gtrsim 6.5$~GeV) the three results agree within $3\%$, while the peak region is sensitive to $\bar{b}_{\rm max}$: the height of the peak is $3.2$, $2.8$ and $2.4$, respectively. For $\bar{b}_{\rm max} = 1~\mathrm{GeV}^{-1}$ the peak becomes narrow and is accompanied by a dip around $\theta \simeq 3.08$, which reflects the rather abrupt cutoff of the $b$-space integrand at $b \sim b_{\rm max}$ by the model of Eq.~\eqref{MNP}. Figure~\ref{fig:eecnp}(b) shows the results for $a = 0.5$, $1$ and $2$ with $\bar{b}_{\rm max} = 2~\mathrm{GeV}^{-1}$. They coincide within $1\%$ for $\theta \lesssim 3.10$ ($q_T \gtrsim 1.9$~GeV), and the height of the peak changes only mildly, from $2.3$ to $2.6$. The shape of the distribution for $q_T \lesssim 2$~GeV is thus controlled by the nonperturbative model, and the variations shown in Fig.~\ref{fig:eecnp} should be regarded as an additional uncertainty of our prediction in the peak region. A determination of these parameters would require a comparison with experimental data.

\section{Dead-cone effect in the HQ EEC}
\label{sec6}

Gluon radiation off an energetic heavy quark is suppressed at angles smaller than $\theta_0 \sim m/E$, which is known as the dead-cone effect. In the back-to-back region of the EEC this suppression removes a part of the phase space responsible for the Sudakov double logarithms, and it therefore changes the logarithmic structure of the observable rather than merely its normalization. As seen in Sec.~\ref{sec53}, it is responsible for the enhancement of the peak of the HQ EEC over the light quark one. In this section we first show how the dead cone manifests itself already in the fixed-order result, and then quantify it at NLL$'$ accuracy through the ratio of the heavy and light quark EECs in $b$ space.

\subsection{Fixed-order signature of the dead cone}
\label{sec61}

We start from the factorization theorem for $1-z \sim m^2/Q^2$, Eq.~\eqref{factHQEECmid}, and evaluate all the factorized functions at common scales $(\mu,\nu_{\pm})$ without any evolution. Using Eqs.~\eqref{Hnlo}, \eqref{JQnlo} and \eqref{Snlo}, the dependences on $\mu$ and $\nu_{\pm}$ cancel except in the coupling, and the integrand in $b$ space at NLO becomes
\begin{align}
\label{FOfull}
H J_{\mQ}^+ J_{\bmQ}^- \tilde{S}\, \Big|_{\rm NLO} &= 1+\frac{\as C_F}{2\pi} \Bigl[ -\ln^2 Q^2\bar{b}^2 + 3 \ln Q^2\bar{b}^2 + \frac{8}{3} \ln m^2\bar{b}^2 + \frac{16}{3} K_0 (mb) - 2 mb K_1 (mb)  \nnb \\
&\hspace{2.3cm} + 2 f_0 (mb) + 2 f_1 (mb) - \frac{103}{9} + \pi^2 \Bigr]\ ,
\end{align}
which depends only on $Q\bar{b}$ and $mb$. This expression has two instructive limits.

For $mb \to 0$ ($Q\gg q_T \gg m$), Eq.~\eqref{mb0} shows that the logarithms of $m\bar{b}$ cancel between $\frac{8}{3}\ln m^2\bar{b}^2$ and $\frac{16}{3} K_0(mb)$, and we obtain
\be
\label{FOlight}
H J_{\mQ}^+ J_{\bmQ}^- \tilde{S}\, \Big|_{\rm NLO} \xrightarrow{mb \to 0} 1+\frac{\as C_F}{2\pi} \Bigl[ -\ln^2 Q^2\bar{b}^2 + 3 \ln Q^2\bar{b}^2 - 4 - \frac{\pi^2}{3} \Bigr]\ ,
\ee
which is the light quark result obtained from Eqs.~\eqref{Hnlo}--\eqref{Snlo}. In this limit the HQ EEC carries the full Sudakov double logarithm $\ln^2 Q^2\bar{b}^2$.

For $mb \to \infty$ ($q_T \ll m$), $\Delta$ in Eq.~\eqref{Delta} vanishes as in Eq.~\eqref{Deltaasym}, so that $J_{\mQ}^{+(1)} + J_{\bmQ}^{-(1)} \to M^{(1)} + \mR_{\mQ}^{(1)}$. Writing $\ln Q^2\bar{b}^2 = \ln m^2\bar{b}^2 + \ln (Q^2/m^2)$, we obtain
\begin{align}
\label{FOheavy}
H J_{\mQ}^+ J_{\bmQ}^- \tilde{S}\, \Big|_{\rm NLO} \xrightarrow{mb \to \infty} 1+\frac{\as C_F}{2\pi} \Bigl[ & -\ln^2 \frac{Q^2}{m^2} - 2 \ln \frac{Q^2}{m^2}\, \ln m^2\bar{b}^2  \nnb \\
& + 3 \ln \frac{Q^2}{m^2} + 2 \ln m^2\bar{b}^2 - 4 + \frac{4\pi^2}{3} \Bigr]\ .
\end{align}
In contrast to Eq.~\eqref{FOlight}, the double logarithm of $\bar{b}$ is absent: the term $-\ln^2 Q^2\bar{b}^2$ is cancelled by $+\ln^2 m^2\bar{b}^2$ contained in $\mR_{\mQ}^{(1)}$, and the $b$ dependence is reduced to a single logarithm, with the coefficient enhanced by $\ln (Q^2/m^2)$.

The first line of Eq.~\eqref{FOheavy} is the dead cone seen in the phase space of a single soft gluon. In the soft limit, the probability for a heavy quark with energy $E = Q/2$ to emit a gluon with energy $\omega$ at an angle $\theta$ is
\be
\label{dPtheta}
dP = \frac{\as C_F}{\pi}\, \frac{d\omega}{\omega}\, d\theta^2\, \frac{\theta^2}{(\theta^2 + \theta_0^2)^2}\ ,~~~\theta_0 = \frac{m}{E}\ ,
\ee
which reduces to the massless distribution $d\theta^2/\theta^2$ for $\theta \gg \theta_0$ and is suppressed by $(\theta/\theta_0)^4$ relative to it inside the dead cone, $\theta \ll \theta_0$. In terms of the transverse momentum $k_T = \omega\theta$ and the rapidity $y = \ln (2/\theta)$ of the gluon, for which the Jacobian is unity, Eq.~\eqref{dPtheta} becomes
\be
\label{dPy}
dP = \frac{\as C_F}{\pi}\, \frac{dk_T^2}{k_T^2}\, dy\ w(y)\ ,~~~ w(y) = \frac{1}{\bigl[1+e^{2(y-y_0)}\bigr]^2}\ ,~~~ y_0 = \ln \frac{Q}{m}\ .
\ee
The mass dependence resides entirely in the weight $w(y)$, which is independent of $k_T$: it approaches unity for $y \ll y_0$ and falls off as $e^{-4(y-y_0)}$ for $y \gg y_0$. In rapidity space the dead cone is therefore a wall located at $y_0 = \ln(Q/m)$, the rapidity of the boosted heavy quark. The emission in the opposite hemisphere is described by the same expression with $y \to -y$.

\begin{figure}[t]
\centering
\includegraphics[width=0.72\linewidth]{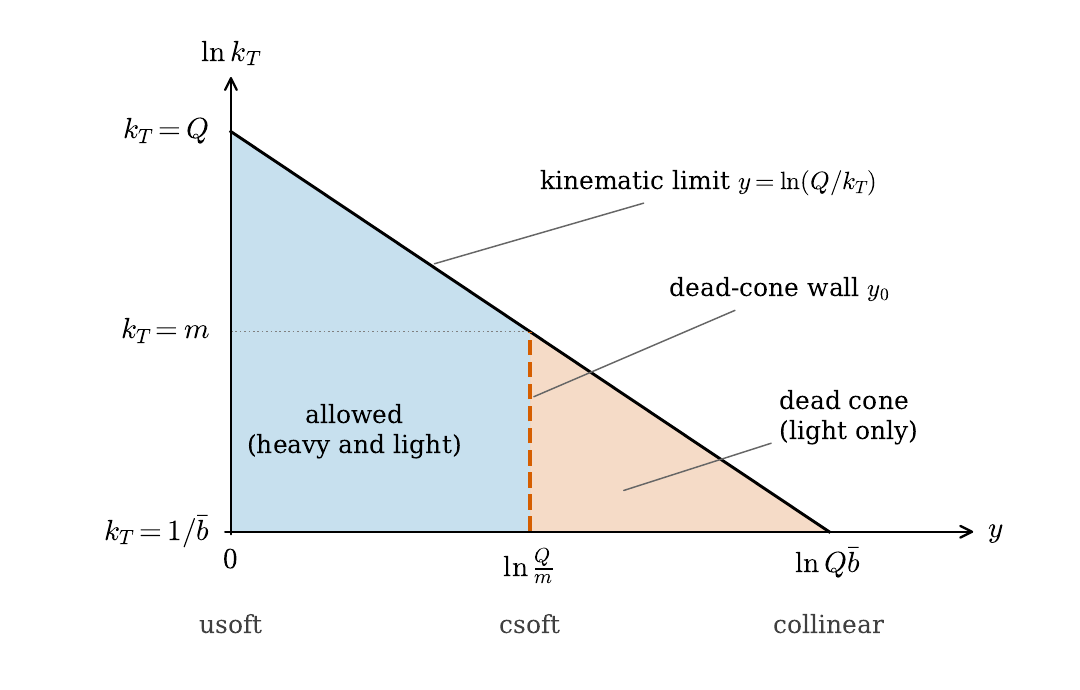}
\caption{\label{fig:lund}
Phase space of a soft gluon in one hemisphere that contributes to the logarithms in $b$ space, $1/\bar{b} < k_T < Q$, for $\bar{b} > 1/m$. For a light quark the rapidity is limited only by the kinematics, $y < \ln (Q/k_T)$, and the whole triangle is available. For a heavy quark the emission beyond the dead-cone wall at $y_0 = \ln (Q/m)$ is suppressed, so that the rapidity range below $k_T = m$ no longer grows as $k_T$ decreases. The labels below the axis indicate the modes located at the corresponding rapidities.}
\end{figure}

The logarithms in $b$ space come from the region $1/\bar{b} < k_T < Q$, weighted by the available rapidity range, as illustrated in Fig.~\ref{fig:lund}. For a light quark, $w = 1$ and the rapidity is bounded only by the kinematic limit $\omega < E$, i.e., $|y| < \ln (Q/k_T)$, so that
\be
\label{PSlight}
-\frac{\as C_F}{\pi} \int^{Q^2}_{1/\bar{b}^2} \frac{dk_T^2}{k_T^2} \ln \frac{Q^2}{k_T^2} = - \frac{\as C_F}{2\pi} \ln^2 Q^2\bar{b}^2\ .
\ee
The rapidity range grows as $k_T$ decreases, and the area of the triangle in Fig.~\ref{fig:lund} gives the double logarithm. For a heavy quark, we can approximate $w(y)$ by a sharp cutoff at the wall, $|y| < \ln (Q/m)$; the smooth edge of $w(y)$ affects only the single logarithms. This cutoff is irrelevant for $k_T > m$, where the kinematic limit is reached first, whereas for $k_T < m$ the rapidity range saturates at $\ln (Q^2/m^2)$ and no longer grows as $k_T$ decreases. For $\bar{b} > 1/m$ we therefore have
\be
\label{PSheavy}
-\frac{\as C_F}{\pi} \Bigl[\int^{Q^2}_{m^2} \frac{dk_T^2}{k_T^2} \ln \frac{Q^2}{k_T^2} + \ln \frac{Q^2}{m^2} \int^{m^2}_{1/\bar{b}^2} \frac{dk_T^2}{k_T^2} \Bigr]= - \frac{\as C_F}{2\pi} \Bigl[ \ln^2 \frac{Q^2}{m^2} + 2 \ln \frac{Q^2}{m^2}\, \ln m^2\bar{b}^2 \Bigr]\ ,
\ee
which reproduces the first line of Eq.~\eqref{FOheavy} including the coefficients. Below $k_T = m$ the available region is a rectangle of fixed width, which grows only in one direction as $b$ increases; this is the origin of the single logarithm of $\bar{b}$.

This picture is in one-to-one correspondence with the modes of the factorization theorems and with their rapidity evolution. The (u)soft mode is located at central rapidity, with the rapidity scale $\nu_u \sim 1/\bar{b}$. For a light quark, or for a heavy quark with $\bar{b} < 1/m$, the other end of the rapidity range is the collinear mode at the kinematic limit, with $\nu_j \sim Q$. For a heavy quark with $\bar{b} > 1/m$, it is instead the csoft mode in Eq.~\eqref{rcs}, which sits at the dead-cone wall; its largest momentum component is $k_{ncs}^+ \sim k_T\, e^{y_0} \sim Q/(m\bar{b})$, which is the characteristic rapidity scale $\nu_r$ in Eq.~\eqref{nur}. The rapidity evolution resums the logarithms of the ratio of the rapidity scales at the two ends of the range,
\be
\label{rapdist}
\ln \frac{\nu_j^2}{\nu_u^2} = \ln Q^2\bar{b}^2~~~(\mbox{light quark})\ ,~~~~~~
\ln \frac{\nu_r^2}{\nu_u^2} = \ln \frac{Q^2}{m^2}~~~(\mbox{heavy quark},~\bar{b} > 1/m)\ .
\ee
For the light quark this logarithm grows with $b$, whereas for the heavy quark it is independent of $b$. The replacement of $\nu_j$ by $\nu_r$ is thus the dead cone in the language of factorization, and the term $+\ln^2 m^2\bar{b}^2$ of the bHQET shape functions $\mB_{\mQ}^+ \mB_{\bmQ}^-$ in Eq.~\eqref{bBnlo}, which removes the double logarithm of $\bar{b}$, is its fixed-order imprint. The dead-cone effect in the HQ EEC is a direct consequence of the refactorization of the HQ EEC jet function, Eq.~\eqref{refacJ}.

Since the Sudakov suppression at large $b$ is weaker for the heavy quark, the HQ EEC is less depleted in the region $q_T \ll m$, and its peak near $z = 1$ is enhanced relative to the light quark case. The fixed-order expression in Eq.~\eqref{FOheavy} is, however, not reliable for $mb \gg 1$ because of the large logarithms, and a quantitative statement requires the resummed result.

\subsection{Dead-cone factor in $b$ space}
\label{sec62}

To quantify the effect we compare the integrands of the heavy and light quark EECs in $b$ space. We write Eq.~\eqref{FLHQEEC} as
\be
\label{WQdef}
\frac{d\bar{\Sigma}_{\mQ}(z\to 1)}{dz} =  \pi Q^2 \int \frac{db}{4\pi}\, b J_0 (b Q\sqrt{1-z})  \exp\bigl[\mM_{\rm{NP}}(b,b_*) \bigr]\, \tilde{W}_{\mQ} (b)\ ,
\ee
where $\tilde{W}_{\mQ}$ denotes the curly bracket in Eq.~\eqref{FLHQEEC} with the expansion in Eq.~\eqref{FOexp}. The light quark EEC at NLL$'$ is given by the same expression with $\tilde{W}_{\mQ}$ replaced by
\be
\label{Wqdef}
\tilde{W}_{q} (b) = \exp\bigl[\mM_F (\mu_h,\mu_r,\mu_u, \nu_j, \nu_u;Q,b_*)\bigr] \Bigl[1+ H^{(1)}(Q,\mu_h) + J_q^{+(1)} + J_{\bar{q}}^{-(1)} + \tilde{S}^{(1)} \Bigr]\ .
\ee
If the same nonperturbative factor $\mM_{\rm NP}$ is employed for both, it cancels in the ratio of the integrands. As discussed in Sec.~\ref{sec53}, the fixed-order factor of the light quark in Eq.~\eqref{Wqdef} becomes negative at large $b$, so that the ratio of the unexpanded integrands is not well defined in that region. We therefore expand the ratio of the fixed-order factors consistently to $\mO(\as)$ and define the dead-cone factor
\be
\label{ddef}
d_{\mQ} (m,b) \equiv \frac{\tilde{W}_{\mQ} (b)}{\tilde{W}_{q} (b)} = \exp \bigl[\mM_L - \mM_F \bigr]  \Bigl[1+ M^{(1)}(m,\mu_m^*) + \mR_{\mQ}^{(1)} - J_q^{+(1)} - J_{\bar{q}}^{-(1)} \Bigr] + \Delta (m,b)\ ,
\ee
where we used $\tilde{U}^{(1)} = \tilde{S}^{(1)}$, and the hard function drops out. By construction, the light quark EEC is recovered from the heavy quark one for $d_{\mQ} \to 1$.

The first ingredient of Eq.~\eqref{ddef} is the difference of the exponentiation factors. From Eqs.~\eqref{facMF} and \eqref{facML}, with $(\mu_j,\mu_s,\nu_s)$ identified with $(\mu_r,\mu_u,\nu_u)$ as in Sec.~\ref{sec51}, we obtain
\begin{align}
\label{MLmMF}
\mM_L - \mM_F &= -4 S_{\Gamma} (\mu_m^*,\mu_r) - 2 \ln \frac{\mu_m^{*2}}{m^2}\, a_{\Gamma} (\mu_m^*,\mu_r) + 2 \ln \frac{\nu_j^2}{\nu_r^{*2}}\, a_{\Gamma} (\mu_r, 1/\bar{b}_*) + \frac{2C_F}{\beta_0} \ln \frac{\as (\mu_m^*)}{\as(\mu_r)}\ .
\end{align}
All the dependence on $Q$, $\mu_h$, $\mu_u$ and $\nu_u$ has cancelled; the canonical rapidity scales enter only through the ratio $\nu_j^2/\nu_r^{*2} = m^2\bar{b}_*^2$ for $\bar{b}_* \ge 1/m$. Equation~\eqref{MLmMF} vanishes for $\bar{b}_* < 1/m$, where $\mu_m^* = \mu_r$ and $\nu_r^* = \nu_j$. For $\bar{b}_* \ge 1/m$ and the default scales $\mu_m^* = m$, $\mu_r = 1/\bar{b}_*$, it reduces to
\be
\label{MLmMFc}
\mM_L - \mM_F = -4 S_{\Gamma} (m,1/\bar{b}_*)  + \frac{2C_F}{\beta_0} \ln \frac{\as (m)}{\as(1/\bar{b}_*)}\ ,
\ee
i.e., the dead-cone factor is governed by the evolution between $\mu_m \sim m$ and $\mu_r \sim q_T$ alone. Since $S_{\Gamma}(m,1/\bar{b}_*) < 0$, the first term is positive and grows with $b$. At leading logarithmic accuracy with the one-loop running coupling,
\be
\label{SLL}
-4 S_{\Gamma} (m,1/\bar{b}_*) \simeq \frac{16\pi C_F}{\beta_0^2\, \as(m)} \Bigl( \ln r + \frac{1}{r} - 1 \Bigr)\ ,~~~ r = \frac{\as(1/\bar{b}_*)}{\as(m)}\ ,
\ee
and expanding Eq.~\eqref{MLmMFc} to $\mO(\as)$ gives
\be
\label{MLmMFfo}
\mM_L - \mM_F = \frac{\as C_F}{2\pi} \Bigl[ \ln^2 m^2\bar{b}^2 - \ln m^2\bar{b}^2 \Bigr] + \mO(\as^2)\ ,
\ee
which are precisely the logarithms by which Eq.~\eqref{FOheavy} differs from Eq.~\eqref{FOlight}. Hence $\exp[\mM_L - \mM_F]$ resums the logarithms of $m\bar{b}$ that distinguish the heavy quark from the light quark, and it is independent of the CM energy $Q$.

The second ingredient is the difference of the NLO fixed-order terms. For $\bar{b}_* \ge 1/m$ and the default scales, Eqs.~\eqref{CQnlo}, \eqref{RUconst} and \eqref{Jqnlo} give
\be
\label{EQmEq}
M^{(1)}(m,m) + \mR_{\mQ}^{(1)} - J_q^{+(1)} - J_{\bar{q}}^{-(1)} = \frac{\as(m) C_F}{2\pi} \Bigl(4 + \frac{\pi^2}{6} \Bigr) + \frac{\as(\mu_r(b_*)) C_F}{2\pi} \Bigl(\frac{3\pi^2}{2} - 4 \Bigr)\ ,
\ee
which contains no logarithm; with a common coupling it reduces to the constant $5\pi^2/3$ by which Eq.~\eqref{FOheavy} differs from Eq.~\eqref{FOlight}. For $\bar{b}_* < 1/m$, where $\mM_L = \mM_F$, Eq.~\eqref{ddef} becomes
\begin{align}
\label{dsmall}
d_{\mQ} (m,b) &= 1 + J_{\mQ}^{+(1)} + J_{\bmQ}^{-(1)} - J_q^{+(1)} - J_{\bar{q}}^{-(1)}  \\
&= 1+ \frac{\as (\mu_r(b_*)) C_F}{2\pi} \Bigl[ \frac{8}{3} \ln m^2\bar{b}^2 + \frac{16}{3} K_0 (mb) - 2 mb K_1 (mb) \nnb \\
&\hspace{3.3cm} + 2 f_0 (mb) + 2 f_1 (mb) - \frac{67}{9} + \frac{4\pi^2}{3} \Bigr]\ , \nnb
\end{align}
which approaches unity as $mb \to 0$, up to corrections of $\mO(m^2b^2)$.

\begin{figure}[t]
\centering
\includegraphics[width=\linewidth]{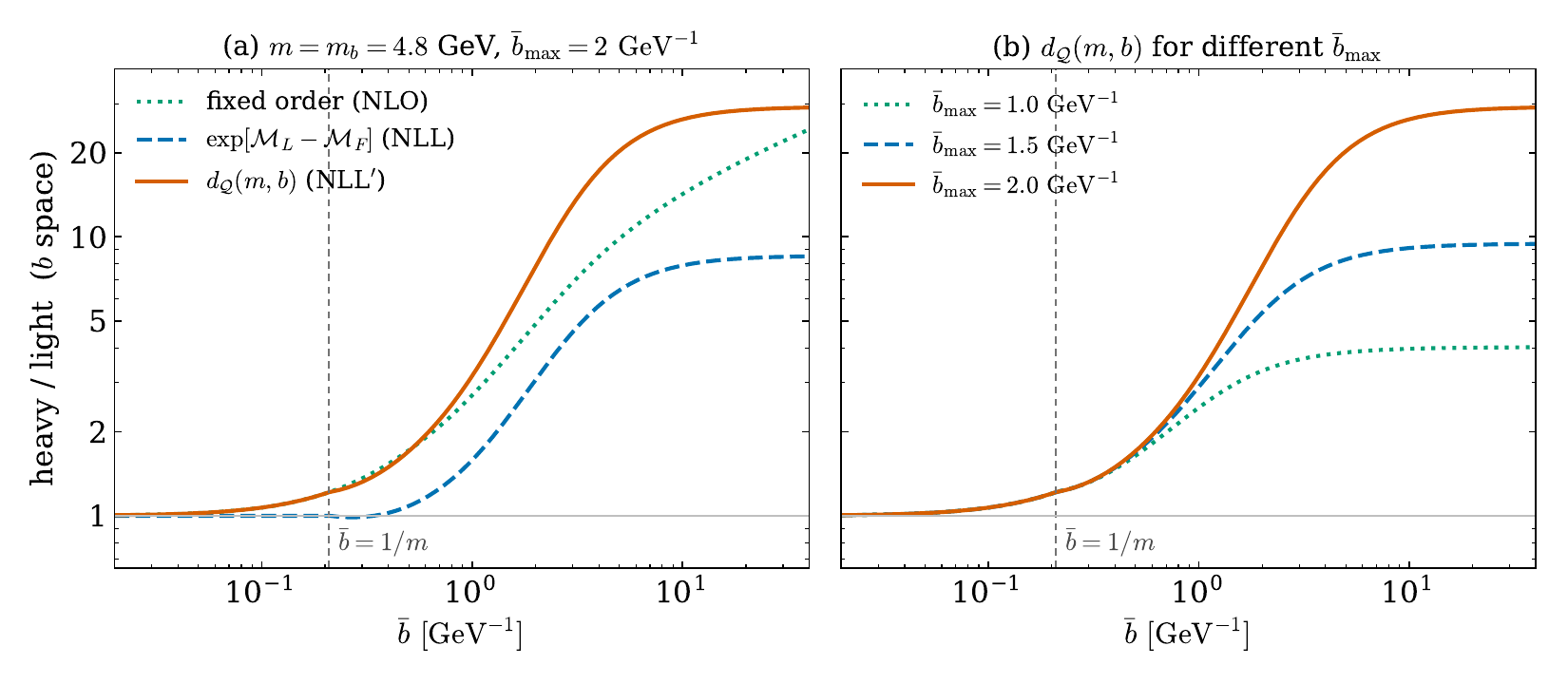}
\caption{\label{fig:deadcone}
Dead-cone factor $d_{\mQ}(m,b)$ of Eq.~\eqref{ddef}, i.e., the ratio of the heavy quark to the light quark EEC in $b$ space, for the $b$ quark with $m = m_b = 4.8$~GeV and the default scales.
(a)~$d_{\mQ}$ at NLL$'$ (solid), the evolution factor $\exp[\mM_L - \mM_F]$ of Eq.~\eqref{MLmMFc} alone (dashed), and the fixed-order NLO ratio, Eq.~\eqref{dsmall} applied to all $b$ (dotted), for $\bar{b}_{\rm max} = 2~\mathrm{GeV}^{-1}$.
(b)~$d_{\mQ}$ for $\bar{b}_{\rm max} = 1.0$ (dotted), $1.5$ (dashed) and $2.0~\mathrm{GeV}^{-1}$ (solid).
The vertical dashed line indicates $\bar{b} = 1/m$. The result is independent of $Q$.}
\end{figure}

In Fig.~\ref{fig:deadcone}, we show $d_{\mQ}(m,b)$ for the $b$ quark. For $\bar{b} < 1/m$ the ratio stays close to unity and deviates from it only through the mass dependence of the HQ EEC jet functions in Eq.~\eqref{dsmall}; it reaches $d_{\mQ} \simeq 1.07$ at $m\bar{b} \simeq 0.5$ and $d_{\mQ} \simeq 1.21$ at $\bar{b} = 1/m$. For $\bar{b} > 1/m$ the ratio increases rapidly: for $\bar{b}_{\rm max} = 2~\mathrm{GeV}^{-1}$ we find
\be
\label{dnum}
\begin{array}{c|cccc}
\bar{b}~[\mathrm{GeV}^{-1}] & 0.3 & 0.5 & 1.0 & 2.0 \\ \hline
\exp[\mM_L - \mM_F] & 0.99 & 1.08 & 1.58 & 3.07 \\
d_{\mQ}(m,b) & 1.32 & 1.70 & 3.17 & 7.83
\end{array}
\ee
Thus the heavy quark integrand exceeds the light quark one by a factor of about three at $\bar{b} = 1~\mathrm{GeV}^{-1}$ ($m\bar{b} \simeq 5$), which is the quantitative measure of the dead-cone effect in the HQ EEC: the Sudakov suppression of the large $b$ region is substantially weaker for the heavy quark. Just above $\bar{b} = 1/m$ the evolution factor is slightly smaller than one, since the single logarithm in Eq.~\eqref{MLmMFfo} dominates over the double logarithm for $\ln m^2\bar{b}^2 < 1$, and the enhancement there is carried by the fixed-order terms. As $b$ increases the evolution factor takes over, and the resummed result departs from the fixed-order ratio [dotted line in Fig.~\ref{fig:deadcone}(a)], which grows only as $\ln^2 m^2\bar{b}^2$.

Two remarks are in order. First, with the $b_*$ prescription the scale $\mu_r = 1/\bar{b}_*$ freezes at $1/\bar{b}_{\rm max}$, so that $d_{\mQ}$ saturates for $b \gg b_{\rm max}$ at a value which depends strongly on $\bar{b}_{\rm max}$, as shown in Fig.~\ref{fig:deadcone}(b). The results for different $\bar{b}_{\rm max}$ agree within a few percent for $\bar{b} \lesssim 0.5~\mathrm{GeV}^{-1}$, and the dependence beyond this region reflects the sensitivity to the nonperturbative regime, where the heavy and light quark EECs need not share the same nonperturbative factor. Second, the non-logarithmic term in Eq.~\eqref{EQmEq} is numerically large owing to the coefficient $3\pi^2/2-4 \simeq 10.8$: it amounts to $0.92$ at $\bar{b} = 0.5~\mathrm{GeV}^{-1}$ and to $1.18$ at $\bar{b} = 1~\mathrm{GeV}^{-1}$, and is responsible for the difference between the solid and dashed lines in Fig.~\ref{fig:deadcone}(a). The evolution factor $\exp[\mM_L-\mM_F]$ is therefore a conservative estimate of the dead-cone enhancement, while the size of the NLO term indicates that higher-order corrections to the normalization of $d_{\mQ}$ can be sizable at large $b$.

Since $d_{\mQ}$ is independent of $Q$, the CM energy affects the dead-cone effect in the $z$ distribution only through the light quark integrand $\tilde{W}_q$ that weights $d_{\mQ}$ in the Fourier--Bessel transform. The region $\bar{b} > 1/m$ dominates for $1-z \lesssim m^2/Q^2$, where the enhancement of the HQ EEC over the light quark EEC is visible in Fig.~\ref{fig:eec-plot}, and it becomes more pronounced at lower $Q$, as observed in Sec.~\ref{sec53}.

\section{Comparison with previous studies}
\label{sec7}

The heavy quark mass effects on the EEC in the back-to-back region have been studied previously in Refs.~\cite{vonKuk:2024uxe,Aglietti:2024zhg,Aglietti:2026tdy}. Here we briefly comment on how our results are related to these works.

In Ref.~\cite{vonKuk:2024uxe}, the HQ TMDFFs were computed at NLO, and the $\mO(\as)$ contribution to the HQ EEC was obtained from their moments for $1-z \sim m^2/Q^2$, which corresponds to the fixed-order content of Eq.~\eqref{factHQEECmid}. For $q_T \ll m$, a bHQET matrix element combined with the TMD soft function was introduced and evaluated at NLO, with its dependence on $Q/m$ governed by the Collins--Soper kernel. In the present work, the csoft shape functions $\mB_{\mQ}^+$, $\mB_{\bar{\mQ}}^-$ and the usoft function $\tilde{U}$ in Eq.~\eqref{factHQEECend} are treated separately, each with its own rapidity scale. At NLO their product is independent of $\nu_{\pm}$,
\be
\label{BBUnlo}
\mB_{\mQ}^+ \mB_{\bar{\mQ}}^- \tilde{U} = 1 + \frac{\as C_F}{\pi} \Bigl(1 - \ln\frac{Q^2}{m^2}\Bigr) \ln \bar{b}^2\mu^2 \ ,
\ee
consistent with Ref.~\cite{vonKuk:2024uxe}. The separate treatment makes the characteristic rapidity scale $\nu_r \sim Q/(m\bar{b})$ in Eq.~\eqref{nur} explicit and leads to the resummed exponent $\mM_L$ in Eq.~\eqref{facML}. Building on this, we have combined the regions $1-z \gtrsim m^2/Q^2$ and $1-z \ll m^2/Q^2$ in Eq.~\eqref{FLHQEEC} and presented numerical results including the nonperturbative contribution.

In Ref.~\cite{Aglietti:2024zhg}, the logarithmic mass effects were resummed in terms of the QCD Sudakov form factor in $b$ space, where for gluon transverse momenta below $m$ the collinear logarithm is replaced by $\ln (Q^2/m^2)$ and an additional function $D(\as)$ for soft radiation appears. At one loop the corresponding coefficient, $A_1 \ln (Q^2/m^2) + D_1 = (C_F/\pi) [\ln (Q^2/m^2) - 1]$, agrees with that in Eq.~\eqref{BBUnlo}, and the associated interpretation as an enlarged dead cone is in line with the discussion in Sec.~\ref{sec6}. No rapidity scale is introduced in that approach; in our framework the corresponding logarithms are generated by the rapidity evolution of the factorized functions. The form factor of Ref.~\cite{Aglietti:2024zhg} accounts for the logarithmic terms only, with the massless and massive expressions joined at $b = b_0/m$, where $b_0 = 2e^{-\gamma_E}$, whereas Eq.~\eqref{FLHQEEC} retains at NLO also the non-logarithmic dependence on $mb$ and the constant terms, within a single expression for all $b$.

The non-logarithmic mass effects were studied in Ref.~\cite{Aglietti:2026tdy}, where the $\mO(\as)$ EEC for massive quarks was evaluated numerically for arbitrary $m/Q$, and a coefficient function depending on the correlation angle was introduced in order to obtain a smooth massless limit. In our framework the corresponding mass dependence is carried by functions of $mb$, namely $J_{\mQ}^{\pm}$ and $\Delta(m,b)$, which interpolate between the massless and the bHQET limits. On the other hand, Ref.~\cite{Aglietti:2026tdy} retains the full dependence on $m/Q$ and the contributions that are not singular as $z \to 1$, which have not been investigated in this paper; in this respect the two analyses are complementary.

Taken together, Refs.~\cite{Aglietti:2024zhg,Aglietti:2026tdy} treat the logarithmic mass effects in $b$ space, with the massless and massive descriptions separated at $q_T = m$, and the non-logarithmic ones through a coefficient function in the angular variable. In our approach the region $1-z \sim m^2/Q^2$ is treated on its own, with the factorization theorem of Eq.~\eqref{factHQEECmid} that retains the full dependence on $mb$, and is distinguished from the region $1-z \ll m^2/Q^2$, where the jet functions are refactorized as in Eq.~\eqref{refacJ}. The two regions are then combined in Eq.~\eqref{FLHQEEC}, where each function is evaluated at its characteristic scale. This allows us to present the resummed HQ EEC distribution over the entire back-to-back region, including the transition around $q_T \sim m$, as shown in Fig.~\ref{fig:eec-plot} together with its scale uncertainty. In particular, the enhancement of the HQ EEC toward the endpoint due to the dead-cone effect, which was observed in Ref.~\cite{Aglietti:2024zhg} at the level of the form factor, is seen here in the full distribution and is quantified in Sec.~\ref{sec6} through the factor $d_{\mQ}(m,b)$.

Finally, we comment on the scope of the present analysis. We have considered the EEC summed over all final-state hadrons in the events initiated by heavy quark pair production, rather than the correlation restricted to heavy hadrons, at leading power in $m/Q$ and $1-z$ and at NLL$'$ accuracy. Extensions beyond this scope are left for future work.

\section{Conclusions}
\label{sec8}

We have studied the heavy quark EEC in the back-to-back region of $e^+e^-$ annihilation, where the heavy quark mass $m$ introduces an additional scale between the CM energy $Q$ and the small transverse momentum $q_T = Q\sqrt{1-z}$. For $1-z \sim m^2/Q^2$, the HQ EEC is factorized in $\rm SCET_M$ in terms of the hard function, the HQ EEC jet functions and the soft function, Eq.~\eqref{factHQEECmid}, where the jet functions carry the full dependence on $mb$. For $1-z \ll m^2/Q^2$, the collinear fluctuations of virtuality $m^2$ are integrated out, and the jet functions are refactorized into a matching coefficient and bHQET shape functions describing the csoft radiation in the boosted heavy quark system, Eq.~\eqref{factHQEECend}. We have computed the shape function at NLO, with the overlap with the usoft mode subtracted, and found that its characteristic rapidity scale is $\nu_r \sim Q/(m\bar{b})$.

Evolving each factorized function in $\mu$ and $\nu_{\pm}$, we have resummed the large logarithms at NLL accuracy in both regions. In the region $1-z \ll m^2/Q^2$, the resummed exponent $\mM_L$ contains, in addition to the logarithms present in the massless case, the logarithms of $m\bar{b}$ generated by the evolution between $\mu_m \sim m$ and $\mu_r \sim 1/\bar{b}$ and by the rapidity evolution between $\nu_r$ and $\nu_u$. The two regions are then combined in Eq.~\eqref{FLHQEEC}, which is valid over the entire large $z$ region at NLL$'$ accuracy.  The scales interpolate between their canonical values in the two regions, and the function $\Delta(m,b)$ retains the full mass dependence of the jet functions at NLO. Supplemented with a nonperturbative factor for $q_T \sim \Lambda_{\rm QCD}$, this expression provides predictions for the HQ EEC down to the endpoint.

As a numerical application, we have presented the $b$ quark EEC at $Q = m_Z$ and $Q = 30$~GeV. Compared with the massless case, the $b$ quark EEC is lower for $q_T \gtrsim m$, while toward the endpoint it develops a higher and narrower peak located closer to $z = 1$. For the $b$ quark at $Q = m_Z$ our result agrees with the PYTHIA simulation within the scale uncertainty, while at $Q = 30$~GeV the perturbative uncertainty of our result is rather large, in particular around the peak. The enhancement near the endpoint is a manifestation of the dead-cone effect -- the suppression of the collinear radiation from the heavy quark for $q_T \ll m$ weakens the Sudakov suppression. We have quantified it by the ratio $d_{\mQ}(m,b)$ of the heavy quark to the light quark EEC in $b$ space, which is independent of $Q$ and grows rapidly for $\bar{b} > 1/m$.

There are several directions in which the present analysis can be extended. The anomalous dimensions needed for NNLL accuracy are available in the literature. At that order, however, secondary heavy quark effects, i.e., the splitting $g \to \mQ\bar{\mQ}$ and the heavy quark loop in the gluon propagator, enter the soft function and the rapidity evolution for $q_T \sim m$, and the number of active flavors differs between the two regions. A consistent treatment of these effects is left for future work. It would also be interesting to match our results onto the fixed-order result away from the back-to-back region, and to combine them with the light-quark contributions in order to assess the mass effects in flavor-inclusive and flavor-tagged measurements of the EEC.

\acknowledgments

LD was supported by Guangxi Natural Science Foundation (grant
No. 2026GXNSFAA00641083) and by the National Natural Science Foundation of China (grant
No. 12665013, No. 12621007). CK was supported by the National Research Foundation of Korea (NRF) grant funded by the Ministry of Science and ICT (Grants No. RS-2021-NR058395, No. RS-2026-25595053). AL is supported in part by the
National Science Foundation under Grant No. PHY-2412696. 
During the preparation of this work, the authors used the large language model Claude (Anthropic) to assist in drafting and improving the text of the manuscript, to implement the numerical evaluation of the analytic results and prepare the corresponding plots, to cross-check the equations and the numerical results against the authors' own calculations, and to survey the related literature. All analytic calculations in this paper were performed by the authors, and all AI-generated content was reviewed and verified against the authors' own results by the authors, who take full responsibility for the content of this publication.




\bibliographystyle{JHEP1}
\bibliography{fullrefs}



\end{document}